\documentclass[runningheads]{llncs}
\usepackage[T1]{fontenc}
\usepackage{amsmath,amssymb}
\usepackage{esvect}
\usepackage{graphicx}
\usepackage{booktabs}
\usepackage{hyperref}
\usepackage{braket}
\usepackage{algorithm}
\usepackage{algpseudocode}
\usepackage{xcolor}

\newcommand{\ZZ}{\mathbb{Z}}
\newcommand{\cres}[2]{\left\{#1\right\}_{#2}}      
                        
\newcommand{\Pdev}{P_{\mathrm{dev}}}

\DeclareMathOperator{\ord}{ord}
\DeclareMathOperator{\ndiv}{div}

\newcommand{\zo}{\{0,1\}}
\newcommand{\ketbra}[2]{\mathinner{\lvert#1\rangle\langle#2\rvert}}
\newcommand{\ehresult}[3]{\shortstack{$#1,\,#2$\\$#3$}}
\newcommand{\ehtop}[1]{\shortstack{$#1$\\\phantom{$0$}}}
\newcommand{\kb}[1]{\ketbra{#1}{#1}}
\DeclareMathOperator{\Tr}{Tr}
\newcommand{\QFT}{\mathrm{QFT}}

\newcommand{\Vbar}{\overline{V}}     
\newcommand{\Sred}{\tilde S}            
\newcommand{\Mwin}[1]{M_{#1}(e)}        
\newcommand{\Unc}{\mathrm{Unc}}
\newcommand{\Phaseup}{\mathrm{Phaseup}}

\newcommand{\SumUpdate}{\textsc{ComputeExponent}}
\newcommand{\Reduce}{\textsc{ReduceExponent}}
\newcommand{\EH}{\textsf{EH}}
\newcommand{\PREplus}{\textsf{PRE\textsuperscript{+}}}

\newcommand{\PPA}{\textsf{PPA}}
\newcommand{\RNSPA}{\textsf{RNS-PA}}
\newlength{\steplabelwidth}
\newlength{\steplabeltmp}
\makeatletter
\newcommand{\steplabels}[1]{\setlength{\steplabelwidth}{4.8em}%
  \@for\@steplabel:=#1\do{%
    \settowidth{\steplabeltmp}{$\scriptstyle\@steplabel$}%
    \addtolength{\steplabeltmp}{0.5em}%
    \ifdim\steplabeltmp>\steplabelwidth
      \setlength{\steplabelwidth}{\steplabeltmp}\fi}}
\makeatother
\newcommand{\stepto}[1]{\xrightarrow{\makebox[\steplabelwidth]{$\scriptstyle#1$}}}
\newlength{\steptowidth}
\newcommand{\stepmid}[1]{\settowidth{\steptowidth}{$\stepto{}$}%
  \mathrel{\makebox[\steptowidth]{$#1$}}}
\newsavebox{\algoboxcontent}
\newenvironment{algobox}[2][\raggedright]{%
  \par\medskip\noindent
  \begin{lrbox}{\algoboxcontent}%
  \begin{minipage}{\dimexpr\linewidth-2\fboxsep-2\fboxrule\relax}%
  {#1\bfseries #2\par}\smallskip}
  {\end{minipage}\end{lrbox}%
  \fbox{\usebox{\algoboxcontent}}\par\medskip}
\newcommand{\Lookup}{\mathrm{Lookup}}
\newcommand{\Add}{\mathrm{Add}}

\newcommand{\AddC}{\mathrm{AddC}}
\newcommand{\CX}{\mathrm{CX}}
\newcommand{\Exp}{\textsc{ComputeResidue}}
\newcommand{\Phase}{\textsc{AccumulatePhase}}
\newcommand{\MS}{\textsf{MS}}
\newcommand{\AccRes}{\textsc{AccumulateResidue}}

\begin{document}

\title{Shor Cuts: Factoring RSA-2048 with Fewer Logical Qubits and Fewer Shots}
\author{André Chailloux\inst{1} \and
Dahmun Goudarzi\inst{1} \and 
Antoine Joux\inst{2}\and
Rémi de La Vieuville \inst{1}\and
Axel Pappalardo\inst{1,3}}
\authorrunning{A. Chailloux et al.} 

\institute{{Alice \& Bob, France}\and
{CISPA Helmholtz Center for Information Security, Germany} \and
{Université Paris-Saclay, UVSQ, CNRS, France}}
\maketitle

\begin{abstract}
Since its publication in 1994, Shor's algorithm, which factors integers in quantum polynomial time, has been studied extensively. At the logical level, where the quantum machine is assumed to be noise-free, successive works have reduced the number of logical qubits needed to factor RSA-2048. In the last decade, it went from around 6\,000 to around 1\,400, at the price of an increase in Toffoli count from about three billion to about 6.5 billion (roughly 0.7 billion per shot on average). These improvements target the three main stages of the algorithm. The classical pre-processing sets up a sound basis and precomputed values. The quantum computation evaluates a periodic function and recovers its period. Finally, the classical post-processing recovers the factors from this period through classical computation.

\medskip
In this work, we propose one improvement at each of these stages. The first comes from an analysis of how RSA-2048 moduli are generated in practice. Their structure lets us save a handful of qubits. The second changes encodings in the computation basis to the phase encoding for some arithmetic, saving a couple of dozen qubits. The third recasts the classical post-processing as a multi-logarithm problem with small exponents, which recovers the logarithm from fewer runs on the quantum computer. Together, these three improvements yield significant savings. At the same qubit count as the state-of-the-art, they reduce the Toffoli count by up to 20\,\%. At the same number of Toffoli gates as the state-of-the-art, they reduce the qubit count by about 100 logical qubits. Pushing the space–time trade-off further, the number of logical qubits can be reduced to about 1\,200, at the cost of slightly fewer than four times as many Toffoli gates.
\end{abstract}

\section{Introduction}

In 1994, Shor~\cite{Shor94,Shor97} introduced a quantum algorithm to solve the integer factorization and discrete logarithm problems in polynomial time, posing a threat to most deployed cryptographic infrastructures. In essence, the algorithm is quite simple. It evaluates an exponentiation function on a quantum computer, recovers the period of that function, and uses a classical post-processing to exactly recover either the factors of an RSA modulus or the underlying discrete logarithm. The input register, which holds the exponent, the workspace required to evaluate the exponentiation function, and the output register together bring the space cost of this algorithm to about $5n$ qubits, where $n$ is the bit size of the problem's target.

\medskip

Since Shor's original algorithm, a line of work has reduced this cost. Seifert~\cite{Seifert01} shrinks the exponent register by trading a single run of the quantum circuit for several runs, called shots, and a post-processing based on simultaneous Diophantine approximation. Ekerå and Håstad~\cite{EH17,Ekera21tradeoffs} reduce the factoring problem to a short discrete logarithm problem, which shrinks this register further, and recover the logarithm from several shots with a lattice-based post-processing. May and Schlieper~\cite{MS22} show that the output register can be compressed to a few qubits. Chevignard, Fouque and Schrottenloher~\cite{CFS25} realize this compression with residue arithmetic, and Gidney~\cite{Gid25} reduces its gate count by two orders of magnitude. Assembled, the state-of-the-art cost of the algorithm has been reduced to $\left(\tfrac{1}{2} + \tfrac{1}{s}\right) n + O(\log n) \ \text{logical qubits}$ at a price of $s+1$ shots.
In parallel, Regev~\cite{Regev25} and Ragavan and Vaikuntanathan~\cite{RV24} lower the asymptotic gate count with a multidimensional variant. 

\medskip

There are two main takeaways from the different layers of optimizations of Shor's algorithm. The first one is to push as much computation as possible to the classical world, through clever pre- and post-processing. The second one is to reduce the dominant cost of the quantum algorithm, namely the arithmetic involved in the computation of the exponentiation. 
The size of the exponent register drives this cost. With the residue arithmetic of~\cite{CFS25,Gid25}, the exponentiation is computed modulo many small primes, one after the other. Both the number of these primes and the cost of each of them grow with the length of the exponent. As a result, a qubit removed from the exponent register saves one logical qubit directly, and the gate count of a shot decreases faster than the register itself. This only holds at a fixed number of shots, however. Shrinking the register by increasing $s$ trades gates per shot for additional shots.

\paragraph{Our contributions.}
In this work, we reduce the cost of the modern Shor algorithm at three places, which act on different parts of the algorithm and therefore combine. The first one is a classical post-processing. Rather than enumerating lattice points close to the target vector, we turn the remaining uncertainty on the logarithm into a multi-logarithm instance with small exponents, which we solve classically. This recovers the logarithm from fewer shots. For RSA-2048 with $s = 8$ and a classical computation of about $2^{30}$ group operations, our simulations need $8.03$ shots on average, whereas the lattice post-processing of~\cite{Eke20} needs approximately $s+1 = 9$ shots.

The second contribution replaces the output register itself. We accumulate the residues of the exponentiation in the phase of the exponent register instead of adding them to an accumulator, by switching the modulus $N$ to the product of the residue primes. This removes the accumulator entirely, and the output distribution of a shot is provably within a total variation distance of about $10^{-4}$ of the ideal one, whereas the truncated and masked accumulator of~\cite{Gid25} deviates from it by about $1.25\,\%$ under a heuristic analysis.

The third contribution is a classical pre-processing that shortens the discrete logarithm before any shot. Deployed RSA moduli are more constrained than arbitrary $n$-bit integers, since key generation fixes the size of both primes up to a small factor. Together with the residues of $N$ modulo $8$ and modulo $3$, this places $p+q$ in a short interval that is computable from $N$ alone. For FIPS~186-5 keys, the logarithm loses between $7$ and $9$ bits for every modulus, and the exponent register between $7$ and $11$ qubits. On RSA-2048 keys collected from Certificate Transparency logs, the average saving is $11.2$ qubits. We also show that, except with negligible probability, a single random base suffices for the whole computation, so that a failed attempt does not require restarting from a new base and recomputing its tables.

Put together, these improvements bring the cost of factoring RSA-2048 with the parameters of~\cite{Gid25} from $1\,432$ to $1\,391$ logical qubits for every FIPS~186-5 modulus, and to $1\,388$ when $N\not\equiv1\pmod{12}$. For these moduli, the expected number of Toffoli gates drops from $6.56\times10^{9}$ to $5.54\times10^{9}$, a reduction of $16\,\%$, and to $5.57\times10^{9}$ for the other ones. Our improvements do not depend on how the arithmetic circuits are optimized. In Appendix~\ref{sec:cost-other}, we also apply them to the circuits of~\cite{SL26}, which were optimized with a search driven by large language models (LLMs).

\section{Preliminaries\label{sec:prelim}}

\paragraph{Number theory.}
Throughout the paper, $N=pq$ is the RSA modulus to factor, where $p$ and $q$ are
distinct odd primes, and $n$ is the number of bits of $N$. For an integer
$M\ge2$, we write $\ZZ_M$ for the ring of integers modulo $M$ and $\ZZ_M^\ast$
for its group of invertible elements. We write $a\equiv b\pmod M$ when $M$
divides $a-b$, and $a\bmod M$ for the representative of $a$ in $[0,M)$. The
order of an element $g\in\ZZ_M^\ast$, denoted by $\ord_M(g)$, is the smallest
integer $r\ge1$ such that $g^r\equiv1\pmod M$.

We use two functions of $N$. Euler's function $\varphi(N)=(p-1)(q-1)$ is the
number of elements of $\ZZ_N^\ast$. The Carmichael function
$\lambda(N)=\operatorname{lcm}(p-1,q-1)$ is the largest order of an element of
$\ZZ_N^\ast$. For every $g\in\ZZ_N^\ast$, the order $\ord_N(g)$ divides
$\lambda(N)$, which itself divides $\varphi(N)$, so that
$g^{\lambda(N)}\equiv g^{\varphi(N)}\equiv1\pmod N$.

\paragraph{Quantum computing.}
We write registers with capital letters and indicate them as subscripts, as in
$\ket{a}_E$. For an integer $M\ge1$, we write $\omega_M=e^{2i\pi/M}$. The
quantum Fourier transform modulo $M$, denoted by $\QFT_M$, maps $\ket{v}$ to
$\frac{1}{\sqrt M}\sum_{z\in\ZZ_M}\omega_M^{z\cdot v}\ket{z}$ for $0\le v<M$.

\section{Modern Shor Algorithm\label{sec:shor}}
In this section, we present in detail the state of the art of Shor's algorithm for factoring. We present the Ekerå--Håstad framework. The additional memory optimizations of~\cite{CFS25,Gid25}, which use the Residue Number System (RNS), are presented in Sect.~\ref{sec:memory}. This algorithm follows three steps:
\begin{enumerate}
	\item A pre-processing step that transforms the factoring instance into a discrete logarithm instance.
	\item The quantum core that outputs pairs $(j,k)$ related to the solution of the discrete logarithm. 
	\item A post-processing step that recovers the discrete logarithm from the pairs $(j,k)$.
\end{enumerate}

A detailed and thorough explanation of each step is given in~\cite{pappalardo2026}.
 
 \subsection{The Pre-Processing Step}
We present there the Ekerå--Håstad pre-processing step. We start from an integer $N = pq$ where $p,q$ are prime numbers and our goal is to recover $p$ and $q$. The pre-processing constructs a discrete logarithm instance from $N$. 
 \begin{algobox}{Algorithm \textsf{PRE} (classical pre-processing)}
 	Input: the modulus $N = pq$. \\
 	Output: $g,x \in \ZZ_N^\ast$ such that $x = g^d \bmod N$.
 	\begin{enumerate}
 		\item Draw $g$ uniformly in $\{2,\dots,N-2\}$. If $\gcd(g,N) \neq 1$, this gcd is a factor of $N$ and we stop.
 		\item Output $g$ and $x = g^{(N-1)/2} \bmod N$.
 	\end{enumerate}
 \end{algobox}
 
Here, finding $d$, combined with the relation $N=pq$, will be enough to recover $p$ and $q$. We provide more details on how we construct the base $g$ and $x$, and what we can say about $d$. 
\subsubsection{Choosing the Base.}
\label{sec:base}
 
The base $g$ is drawn uniformly from $\{2,\dots,N-2\}$. It is invertible
modulo $N$ unless $\gcd(g,N)$ is a factor of $N$, which happens with negligible
probability. The only requirement on $g$ is that its order $r=\ord_N(g)$ is
large enough, which a random base satisfies with overwhelming probability. We
state this condition in Sect.~\ref{sec:core}, where the registers are defined.
 
\subsubsection{Reduction to a Short Discrete Logarithm.}
\label{sec:sdl}
 
Since $p$ and $q$ are odd, $\lambda(N)$ divides $\varphi(N)/2$, so
$g^{\varphi(N)/2}\equiv1\pmod N$. With $d=(p+q-2)/2$, we have
$(N-1)/2=\varphi(N)/2+d$, which gives
\begin{equation}
  x = g^{(N-1)/2} \bmod N = g^{d} \bmod N .
  \label{eq:x}
\end{equation}
The target $x$ is computed classically and $d$ has only $m\approx n/2$ bits.
Once $d$ is known, $p$ and $q$ are the roots of
\begin{equation}
  z^2-(2d+2)\,z+N=0 .
  \label{eq:quadratic}
\end{equation}
Since $\varphi(N)$ is unknown, the registers are sized from the public bound
$d<2^m$. 
 
\subsection{Quantum Core}
\label{sec:core}

The function $f(a,b)=g^{a}x^{-b}=g^{a-bd}\bmod N$ satisfies
$f(a_1,b_1)=f(a_2,b_2)$ if and only if $a_1-b_1d\equiv a_2-b_2d\pmod r$, so it is constant
and separating on the cosets of the lattice
$H=\langle(r,0),(d,1)\rangle\subset\ZZ^2$. Recovering $H$ gives $d\bmod r$,
which equals $d$ under condition~\eqref{eq:order-cond} below.

So we start from our discrete logarithm instance $g,x \in \ZZ_N$ with $x = g^d \bmod N$ and $0 \le d < 2^m$.
Let $s\ge2$ be an integer parameter and let $\tau_s=\lceil m/s\rceil$. A \emph{shot}
puts two exponent registers of $\tau_s+m$ and $\tau_s$ qubits in uniform
superposition, evaluates $f(a,b)$, applies quantum Fourier
transforms of sizes $Q_a = 2^{\tau_s+m}$ and $Q_b = 2^{\tau_s}$, and measures $(j,k)$.
We denote by $E$ the register formed by the two exponent registers, which has
$n_e=2\tau_s+m$ qubits.
The analysis of~\cite[Thm.~1]{EH17} requires that the exponent $a-bd$ does not
wrap around modulo $r$ on these registers, which holds when
\begin{equation}
  r \ge 2^{\tau_s+m} + 2^{\tau_s} d.
  \label{eq:order-cond}
\end{equation}
Since $\varphi(N)\approx N$, this condition holds as
soon as $\varphi(N)/r\lesssim 2^{n-\tau_s-m}$. By~\cite[Sect.~5.2.4]{EH17}, it holds with
overwhelming probability for a random base, and we come back to this point in
Sect.~\ref{sec:one-g}.

\begin{algobox}{Algorithm \EH\ (Ekerå--Håstad~\cite{EH17}), one shot}
	\begin{enumerate}
		\item Construct the state
		\begin{equation*}
			\ket{\psi}=\frac{1}{\sqrt{Q_aQ_b}}\sum_{a,b}\ket{a,b}_E\ket{f(a,b)}_F .
		\end{equation*}
		\item Discard the register $F$.
		\item Apply $\QFT_{Q_a}\otimes\QFT_{Q_b}$ on $E$ and measure it in the computational
		basis. Output the result $(j,k)$.
	\end{enumerate}
\end{algobox}

We now explain what a pair $(j,k)$ tells us about $d$. We write $\cres{z}{M}$ for the representative of $z$ modulo $M$ that lies in $[-M/2,M/2)$, and we say that a pair $(j,k)$ is \emph{good} when
\begin{equation}
  \bigl|\cres{dj+2^m k}{2^{\tau_s+m}}\bigr| \le 2^{m-2},
  \label{eq:good}
\end{equation}
which means that $dj+2^mk$ is close to a multiple of $2^{\tau_s+m}$. A shot outputs a good pair with fairly high probability. Since $j$ and $k$ are known, such a pair gives roughly $\tau_s\approx m/s$ bits of information on $d$, which has $m$ bits. This is why about $s$ shots are needed, and we explain in the post-processing step how to recover $d$ from the pairs that they output.

In the original Ekerå--Håstad version, $f$ is fully computed in an extra register of size $n$. The recent memory optimizations that avoid this register are presented in Sect.~\ref{sec:memory}.

\subsection{The Post-Processing Step}
\label{sec:post}

The post-processing part takes $s$ pairs $(j_1,k_1),\dots,(j_s,k_s)$ and tries to recover $d$, from which we can recover $p$ and $q$. 

 \begin{algobox}{Algorithm \textsf{POST} (classical post-processing)}
	Input: the modulus $N = pq$, the discrete logarithm instance $(g,x)$ given by pre-processing and the pairs $(j_1,k_1),\dots,(j_s,k_s)$ given by the quantum core.  \\
	Output: $p,q$.
\end{algobox}

Each good pair gives a linear constraint on $d$ modulo $2^{\tau_s+m}$, which holds up to a small error. To combine $s$ such constraints, we consider the lattice $\mathcal{L}(\mathbf{M})$ generated by the rows of the matrix
\[
\mathbf{M}=\begin{pmatrix}
	j_1 & j_2 & \cdots & j_s & 1\\
	2^{\tau_s+m} & 0 & \cdots & 0 & 0\\
	0 & 2^{\tau_s+m} & \cdots & 0 & 0\\
	\vdots & \vdots & \ddots & \vdots & \vdots\\
	0 & 0 & \cdots & 2^{\tau_s+m} & 0
\end{pmatrix}.
\]
The key property is that the vector
\[
\mathbf{D}=\bigl(\cres{dj_1}{2^{\tau_s+m}},\;\cres{dj_2}{2^{\tau_s+m}},\;\dots,\;\cres{dj_s}{2^{\tau_s+m}},\;d\bigr),
\]
which is $d$ times the first row plus multiples of the other rows, belongs to the lattice and is close to the vector
\[
\mathbf{K}=\bigl(-2^mk_1,\;-2^mk_2,\;\dots,\;-2^mk_s,\;0\bigr),
\]
which we know. More precisely, up to multiples of $2^{\tau_s+m}$ in the first $s$ coordinates, which are lattice vectors, we have
\[
\mathbf{D}-\mathbf{K}=(\varepsilon_1,\varepsilon_2,\dots,\varepsilon_s,d)
\quad\text{with}\quad
\varepsilon_i=\cres{dj_i+2^mk_i}{2^{\tau_s+m}},
\]
and $|\varepsilon_i|\le2^{m-2}$ when the pairs are good. So we look for a vector of $\mathcal{L}(\mathbf{M})$ of the form
\[
\mathbf{K}+(\varepsilon'_1,\dots,\varepsilon'_s,d')
\quad\text{with}\quad
|\varepsilon'_i|\le2^{m-2}\ \text{ and }\ 0\le d'<2^m,
\]
and its last coordinate $d'$ is our candidate for $d$. The lattice has determinant $2^{(\tau_s+m)s}$, while the vectors of this form lie in a box of volume $2^{(m-1)s+m}$, which is smaller by a factor at least $2^s$ because $s\tau_s\ge m$. We then expect $\mathbf{D}$ to be the only such vector. Finding it is a closest vector problem in dimension $s+1$, which is easy to solve when $s$ is small~\cite{EH17}. We come back to this lattice in Sect.~\ref{sec:post-treatment}.

It remains to say how many shots are needed, since a shot does not always output a good pair. The original analysis~\cite{EH17} takes about $8s$ shots and tries all the subsets of $s$ pairs. Ekerå~\cite{Eke20} later estimated by simulation that, for small values of $s$ such as $s=8$, $s+1$ shots are enough for the lattice step to succeed with probability about $0.99$. The memory optimizations of Sect.~\ref{sec:memory} add a small probability $\Pdev$ that the output of a shot cannot be used. Counting each such shot as a lost shot, the expected number of shots is
\begin{equation}
\frac{s+1}{(1-\Pdev)\cdot0.99}\,,
\label{eq:shots}
\end{equation}
which is about $9.2$ for RSA-2048 with $s=8$ and $\Pdev\approx1.25\,\%$~\cite[Table~5]{Gid25},\cite[Eq.~(60)]{pappalardo2026}. This formula only holds for small values of $s$, since it relies on the fact that $s+1$ shots are enough.

Finally, from $d = \frac{p+q-2}{2}$ and $N = pq$, we recover $p$ and $q$ as the roots of~\eqref{eq:quadratic}. These roots are non-trivial factors of $N$ only if the candidate for $d$ is correct, so a wrong candidate is always detected. In that case, we can run the lattice step again on another subset of the shots, or start again with a new base $g$.

\section{Post-Processing}
\label{sec:post-treatment}


After running several separate instances of the modern Shor algorithm as described in Section~\ref{sec:shor}, we obtain a list of pairs $(j,k)$. For this section only, we use the notation $n$ for the number of such pairs.

The reconstruction technique proposed in~\cite{EH17} and~\cite{Eke20} is based on integrating $n$ pairs $(j,k)$ into the $(n+1)$-dimensional lattice generated by the rows of the following matrix:
\[
{\bf M}=\begin{pmatrix}
    j_1 & j_2 & \cdots & j_n & 1\\
    2^{m+\tau_s}& 0 & \cdots & 0 & 0\\
    0 & 2^{m+\tau_s}& \cdots & 0 & 0\\
    \vdots & \vdots &\ddots& \vdots &\vdots\\
    0 & 0 &\cdots & 2^{m+\tau_s} &0  
\end{pmatrix}
\]
The key property in the reconstruction is that the vector:
\[
{\bf D}=\begin{pmatrix}
    -2^m\,k_1+\varepsilon_1, -2^m\,k_2+\varepsilon_2, \cdots , -2^m\,k_n+\varepsilon_n, d
\end{pmatrix},
\]
where $\varepsilon_i=\{d\,j_i+2^m\,k_i\}_{2^{m+\tau_s}}$ as in Section~\ref{sec:post}, belongs to the lattice, since its $i$-th coordinate is congruent to $d\,j_i$ modulo $2^{m+\tau_s}$, and is close to the vector:
\[
{\bf K}=\begin{pmatrix}
    -2^m\,k_1, -2^m\,k_2, \cdots , -2^m\,k_n, 0
\end{pmatrix}.
\]
More precisely:
\[
\bf{D-K}=\begin{pmatrix}
    \varepsilon_1, \varepsilon_2, \cdots , \varepsilon_n, d
\end{pmatrix}
\]
is a short vector encoding the distance of $\bf K$ to the lattice $\mathcal{L}(\bf M).$ 

To recover $\bf D$ from $\bf K$,~\cite{EH17} and~\cite{Eke20} introduce two different arguments that bound the distance of $\bf K$ to the lattice $\mathcal{L}(\bf M).$ The older argument in~\cite{EH17} simply asserts that if all pairs $(j_i,k_i)$ are good, then each $|\varepsilon_i|$ is bounded by $2^{m-2}$, thus directly getting a bound on $\|{\bf D-K}\|.$ The more recent approach of~\cite{Eke20} instead estimates the expected value of $R=\|{\bf D-K}\|$ by using a simulator to generate the pair $(j,k)$. This provides a more efficient recovery. When $R$ is not too large, the vector $\bf D$ can be obtained by applying Babai's rounding on $\bf K$. In~\cite{Eke20}, it is also proposed as an alternative to enumerate vectors in a ball of radius $R$ around $\bf K.$ However, the main analysis relies on Babai's rounding.

One noteworthy complication in this lattice reconstruction is the need to deal with  bad $(j,k)$ pairs that correspond to a large $\varepsilon$, since they make $R$ large and cause failure of the close vector strategy. In~\cite{EH17}, this is achieved by testing the reconstruction on several subsets of the pairs until a success occurs. In~\cite{Eke20}, the option of using subsets is left open. However, the main table [Table 1 of~\cite{Eke20}], reports success rates achieved by using all the available pairs in a single lattice.

We propose two new contributions that  exploit the lattice $\mathcal{L}(M)$ in a more fruitful way. The first idea remarks that centering the discrete logarithm around $0$ offers a small gain compared to having it in the interval $[0;2^m-1].$ There are two ways to benefit from centering. First, a classical centering which replaces the vector $K$ by:
\[
{\bf K'}=\begin{pmatrix}
    -2^m\,k_1, -2^m\,k_2, \cdots , -2^m\,k_n, 2^{m-1}
\end{pmatrix}.
\]
This replaces $\bf{D-K}$ by 
\[
\bf{D-K'}=\begin{pmatrix}
    \varepsilon_1, \varepsilon_2, \cdots , \varepsilon_n, d-2^{m-1}
\end{pmatrix},
\]
with a shorter last coordinate.

The second centering approach centers the discrete logarithm before running the quantum part of the algorithm, this can be achieved by replacing the target group element $h$ by $h\,g^{-2^{m-1}}.$ This reduces the distance to the lattice in the exact same way as classical centering. In addition, it also improves the $(j,k)$ distribution. Indeed, it is remarked in~\cite{Eke20} that larger values of $d$ give a higher fraction of bad pairs. Furthermore, the distribution has a sign symmetry, a pair $(j,k)$ for $d$ has the same probability as the pair $(-j,k)$ for $-d$. The effect of this centering is essentially equivalent to lowering the exponent size by one bit with the standard approach. 

The second improvement is based on the  idea of trying many vectors close to $\bf K$ without enumerating lattice points. Instead, we replace the enumeration by a different post-processing on a classical computer: the computation of a multi-logarithm instance with small exponents.

For this, let us first construct $\bf B$ a LLL-reduced basis\footnote{Since we are in small dimension, we could also use a stronger BKZ-reduced basis. However, LLL-reduced is good enough for our purpose.} of $\mathcal{L}(M)$, whose rows are the basis vectors. 
Since $\bf K$ is known, after LLL-reduction, we can use Babai nearest plane algorithm with the basis $\bf B$ to obtain a lattice vector ${\bf K_0}$ close to $\bf K$. Since both $\bf D$ and $\bf K_0$ are lattice vectors close to $\bf K$ (or $\bf K'$), their difference is a short lattice vector. As a consequence, it has a coordinate vector $\bf X$ in the basis spanned by $\bf B$. We can write:
\[ \bf D= K_0 +XB.\]

In particular, equality holds for the last coordinate of $\bf D$ which is equal to $d$. Thus:
\[
d={\bf K_0}_{n+1}+ \sum_{i=1}^{n+1} x_i\,{\bf B}_{i,n+1}.
\]

Exponentiation in basis $g$ on both sides transforms the equation into a multi discrete logarithm problem, namely:
\[
g^d\cdot g^{-{\bf K_0}_{n+1}}=\prod_{i=1}^{n+1}\left(g^{{\bf B}_{i,n+1}}\right)^{x_i}.
\]

We now want to solve this problem classically, and for this we need upper bounds on the exponents. To understand why such bounds are credible, we go back to the lattice formulation. It is important to recall that, after running LLL, the basis $\bf B$ can be written as:
\[ \bf B= Mu\cdot B^{*},\]
where $B^{*}$ is the Gram-Schmidt orthogonalized basis of $\bf B$ and the matrix $\bf Mu$ is lower-triangular with $1$s on its diagonal. Furthermore, its off diagonal entries satisfy $|\mu_{i,j}|\leq 1/2.$

We have written the lattice vector ${\bf D-K_0}$ as $\bf XB$. Let $\bf Y=X\cdot Mu,$ and write ${\bf D-K_0=YB^{*}}.$ 

Since $\bf{K_0}$ is Babai's nearest plane approximation of $\bf K$, we have: ${\bf K-K_0=\delta B^{*}},$ where $\delta$ has coordinates in $[-1/2;1/2],$ thus $\bf D-K=(Y-\delta)B^{*}.$

Due to the orthogonality of $B^{*},$ we have:
\[
\|{\bf D-K}\|^2=\sum_{i=1}^{n+1}({\bf Y}_i-\delta_i)^2\|{\bf B^{*}}_i\|^2=R^2.
\]
By an arithmetic/geometric mean argument we can conclude that:
\[\prod_{i=1}^{n+1}|{\bf Y}_i-\delta_i|\leq \frac{(R/\sqrt{n+1})^{n+1}}{\det(\mathcal{L}(B))}.\]

Since $\bf Y$ and $\bf X$ are related by the matrix $\bf Mu$ which has small entries, it is natural to expect a similar looking bound on the product of coordinates of $\bf X$. Unfortunately, direct bounds are quickly degraded by parasitical factors of the form $2^{\Theta(s^2)}.$ To circumvent this problem, we proceed as in~\cite{Eke20} and use Ekerå's sampler~\cite{Ekera_Qunundrum} to estimate the size of the multi-logarithm instances. More precisely, for a logarithm of $m=1\,016$ bits, which is the size given by the pre-processing of Section~\ref{sec:pre} when $N\bmod12\neq1$, and for several values of $s$, we show in Table~\ref{tab:reconstruction1016-by-s} a comparison between Ekerå's method, with or without quantum centering and subset enumeration and our reconstruction. For ours, we use both centering and subset enumeration, further, we allow $\bf X$ with coordinates in $[-c;c]$. Remember that  multi-logarithms have a square-root time complexity, namely a cost of:
\[(2c+1)^{\lceil (n+1)/2\rceil}.\] For $s=8$, with up to $s+1$ pairs, we have $n$ at most equal to $9$. As a consequence, letting $c=31$, we find that 
the total classical cost of each attempt is a small multiple $63^5<2^{30}$ operations. The $2^{30}$ is somewhat arbitrary, but was chosen to represent an easy classical computation on current computers. For the other values of $s$, we take the largest $c$ that keeps this cost below $2^{30}$.

With these choices, we see in Table~\ref{tab:reconstruction1016-by-s} that, for $s=8$, all previous variations essentially required $s+1=9$ pairs to conclude with high probability. By contrast, on average, our new technique only needs an average number of pairs slightly above~$s.$

\begin{table}[htbp]
  \centering
  \caption{Reconstruction over 10000 trials per parameter set,
    with $m=1016$ and LLL reduction.}
  \label{tab:reconstruction1016-by-s}
  \setlength{\tabcolsep}{3pt}
  \begin{tabular}{@{}r@{\hspace{0.8em}}r@{\hspace{0.8em}}r@{\hspace{1em}}cc cc c@{}}
    \toprule
    & & & \multicolumn{2}{c}{Eker{\aa}--Babai}
        & \multicolumn{2}{c}{Eker{\aa}--Babai + subsets}
        & Multilog \\
    \cmidrule(lr){4-5} \cmidrule(lr){6-7} \cmidrule(l){8-8}
    $s$ & $\tau_s$ & $c$
        & Uncentered & Centered
        & Uncentered & Centered
        & Centered \\
    \midrule
    \ehtop{6} & \ehtop{170} & \ehtop{90}
      & \ehresult{\mbox{---}}{9991}{7.001}
      & \ehresult{\mbox{---}}{9993}{7.001}
      & \ehresult{168}{9991}{6.984}
      & \ehresult{2061}{9996}{6.794}
      & \ehresult{9945}{10000}{6.006} \\
    \addlinespace
    \ehtop{7} & \ehtop{146} & \ehtop{31}
      & \ehresult{\mbox{---}}{9990}{8.001}
      & \ehresult{\mbox{---}}{9993}{8.001}
      & \ehresult{355}{9991}{7.965}
      & \ehresult{2338}{9996}{7.767}
      & \ehresult{9845}{9998}{7.016} \\
    \addlinespace
    \ehtop{8} & \ehtop{127} & \ehtop{31}
      & \ehresult{\mbox{---}}{9989}{9.001}
      & \ehresult{\mbox{---}}{9992}{9.001}
      & \ehresult{0}{9989}{9.001}
      & \ehresult{136}{9992}{8.987}
      & \ehresult{9737}{10000}{8.026} \\
    \addlinespace
    \ehtop{9} & \ehtop{113} & \ehtop{15}
      & \ehresult{\mbox{---}}{9980}{10.002}
      & \ehresult{\mbox{---}}{9985}{10.002}
      & \ehresult{0}{9980}{10.002}
      & \ehresult{162}{9985}{9.985}
      & \ehresult{9423}{9999}{9.058} \\
    \addlinespace
    \ehtop{10} & \ehtop{102} & \ehtop{15}
      & \ehresult{\mbox{---}}{9937}{11.006}
      & \ehresult{\mbox{---}}{9953}{11.005}
      & \ehresult{7}{9937}{11.006}
      & \ehresult{397}{9955}{10.965}
      & \ehresult{9434}{10000}{10.057} \\
    \addlinespace
    \ehtop{11} & \ehtop{93} & \ehtop{9}
      & \ehresult{\mbox{---}}{9857}{12.014}
      & \ehresult{\mbox{---}}{9894}{12.011}
      & \ehresult{29}{9857}{12.011}
      & \ehresult{660}{9900}{11.944}
      & \ehresult{9152}{10000}{11.085} \\

    \addlinespace
    \ehtop{13} & \ehtop{79} & \ehtop{6}
      & \ehresult{\mbox{---}}{9516}{14.048}
      & \ehresult{\mbox{---}}{9636}{14.036}
      & \ehresult{49}{9519}{14.043}
      & \ehresult{773}{9666}{13.956}
      & \ehresult{8697}{9996}{13.131} \\
    \addlinespace
    \ehtop{18} & \ehtop{57} & \ehtop{3}
      & \ehresult{\mbox{---}}{5814}{19.419^{*}}
      & \ehresult{\mbox{---}}{6851}{19.315^{*}}
      & \ehresult{1}{5814}{19.419^{*}}
      & \ehresult{44}{6872}{19.308^{*}}
      & \ehresult{5555}{9696}{18.475} \\

    \bottomrule
  \end{tabular}

  \smallskip
  \begin{minipage}{0.96\linewidth}
    \footnotesize
    Each cell gives cumulative successes by $s$ and $s+1$ shots
    (upper line) and mean shots used (lower line). The mean counts
    $s+2$ shots for the trials that are not solved by $s+1$ shots.
    $^{*}$Lower bound: for $s=18$, many trials of Eker{\aa}'s
    reconstruction are not solved by $s+1$ shots.
  \end{minipage}
\end{table}

\section{Shor's Algorithm via Phase Accumulation}
\label{sec:phase}

In this section, we show how to combine the Residue Number System (RNS) techniques of~\cite{CFS25}
with a computation in the phase, as in~\cite{KY24}, in order to further reduce
the number of qubits of Shor's algorithm. We first describe in more depth the
state of the art for the quantum part of this algorithm, with all the memory
optimizations of~\cite{Gid25}. We then present our improvements.

\subsection{Memory Optimizations Using the Residue Number System}
\label{sec:memory}\label{sec:rns}

We go back to the $\EH$ Algorithm of Sect.~\ref{sec:core}.
Without counting auxiliary qubits, this algorithm requires at least $|E| + |F| = n_e + n$ logical qubits. There is an important line of work that aims to replace the $F$ register with a much smaller register. May and Schlieper showed that this register can be replaced with a highly compressed version of $f(a,b)$. 

\begin{algobox}{Algorithm \MS\ (May--Schlieper~\cite{MS22}), one shot}
	Consider a register $T$ and a hash function $h : \zo^n \rightarrow \zo^{|T|}$.
	\begin{enumerate}
		\item Construct the state
		\begin{equation*}
			\ket{\psi}=\frac{1}{\sqrt{Q_aQ_b}}\sum_{a,b}\ket{a,b}_E\ket{h(f(a,b))}_T .
		\end{equation*}
		\item Discard the register $T$.
		\item Apply $\QFT_{Q_a}\otimes\QFT_{Q_b}$ on $E$ and measure it in the computational
		basis. Output the result $(j,k)$.
	\end{enumerate}
\end{algobox}

This variant replaces the register $F$ by the register $T$ of $|T|$ qubits. May and Schlieper showed that, when $h$ is drawn from a universal family of hash functions, each output $(j,k)\neq(0,0)$ keeps its probability up to the factor $1-2^{-|T|}$ on average over $h$, and the rest of the probability goes to the output $(0,0)$~\cite[Thm.~7]{MS22}. The outputs other than $(0,0)$ therefore keep their relative probabilities, so that no error is introduced in the pairs that are used, and the only cost is that the expected number of shots is multiplied by $1/(1-2^{-|T|})$. In particular, this register can be reduced to a single qubit at the cost of twice as many shots. However, the naive computation of $h(f(a,b))$ first computes $f(a,b)$ in a quantum register and then computes $h(f(a,b))$. Even if the final state has fewer qubits, we still need $n$ extra auxiliary qubits to build it, and the memory advantage is lost. 

The question becomes whether there are functions $h$ such that $h(f(a,b))$ can be computed with a small number of auxiliary qubits, but such that the output distribution of the pairs $(j,k)$ remains close to the one of the \EH{} algorithm. This question was answered positively by Chevignard, Fouque and Schrottenloher~\cite{CFS25}. They choose $h$ to be the least significant bits of $f(a,b)$ plus a randomization operation. They show how to compute $h(f(a,b))$ with a small number of auxiliary qubits, in particular without needing to compute all of $f(a,b)$. Moreover, they show that the output distribution of the algorithm is close to the ideal one. Their main idea is to use Residue Number System (RNS) techniques, which replace the operations modulo $N$ by operations modulo many small primes. This approach has then been improved by Gidney~\cite{Gid25}, and is the current state of the art for estimating physical resources required to run Shor's algorithm (see e.g.~\cite{pappalardo2026}).

We now describe the corresponding circuit of~\cite{CFS25,Gid25}, which we
call the RNS oracle as in~\cite{pappalardo2026}. We
go into the details, since this oracle is the part of the algorithm that we
modify in the rest of this section. We
first explain how the RNS is used, and we then give the quantum algorithm.

\paragraph{From a product modulo $N$ to small residues.}
We write $e=(a,b)$ for the content of the register $E$, seen as an integer of
$n_e$ bits $e_0,\dots,e_{n_e-1}$, where the first $\tau_s+m$ bits are the bits
of $a$ and the last $\tau_s$ bits are the bits of $b$, and we write
$f(e)=f(a,b)$. Each bit $e_v$ contributes a factor $M_v^{e_v}$ to $f(e)$,
where
\begin{equation*}
  M_v=
  \begin{cases}
    g^{2^{v}}\bmod N & \text{for } 0\le v<\tau_s+m,\\[2pt]
    x^{-2^{\,v-(\tau_s+m)}}\bmod N & \text{for } \tau_s+m\le v<n_e.
  \end{cases}
\end{equation*}
As in~\cite{Gid25}, the bits of $e$ are grouped into $K=\lceil n_e/w_1\rceil$
windows of $w_1$ bits, and each window selects one \emph{multiplier}. For
all $t\in[1,K]$, the multiplier of window $t$ is
\begin{equation}
  \Mwin{t}=\prod_{v=(t-1)w_1}^{tw_1-1}M_v^{\,e_v}\bmod N ,
  \label{eq:sp-mk}
\end{equation}
where the indices $v\ge n_e$ are omitted in the last window, so that
$f(e)=\prod_{t}\Mwin{t}\bmod N$. We always write it with its argument $e$, in
order to distinguish it from the factor $M_v$ of a single bit. It depends only
on the $w_1$ bits of window $t$, so its $2^{w_1}$ values are computed
classically.

Since a multiplication modulo $N$ requires registers of $n$ qubits, the idea
of~\cite{CFS25} is to consider instead the product
\begin{equation}
  \Vbar(e)=\prod_{t=1}^{K}\Mwin{t}
  \label{eq:sp-vbar}
\end{equation}
over the integers, without any reduction modulo $N$, so that
$f(e)=\Vbar(e)\bmod N$ and $\Vbar(e)<N^{K}$. This number is much too large to
be written in a register, but we can work with its residues modulo small
primes. We take a set $P=\{p_1,\dots,p_{|P|}\}$ of distinct primes of $\ell$
bits, whose product $L=\prod_{i=1}^{|P|}p_i$ satisfies $L\ge N^{K}$, and we
let $r_i(e)=\Vbar(e)\bmod p_i$. By the Chinese Remainder Theorem, these
residues determine $\Vbar(e)$, and we have
\begin{equation}
  \begin{aligned}
    \Vbar(e)&=\sum_{i=1}^{|P|}r_i(e)\,u_i\bmod L ,\\
    f(e)&=\Bigl(\sum_{i=1}^{|P|}r_i(e)\,u_i\bmod L\Bigr)\bmod N ,
  \end{aligned}
  \label{eq:rns-crt}
\end{equation}
where $u_i=\frac{L}{p_i}\bigl(\bigl(\tfrac{L}{p_i}\bigr)^{-1}\bmod p_i\bigr)$.
The quantum algorithm goes through the primes one after the other. For each prime $p_i$,
it computes the residue $r_i(e)$, which only has $\ell$ bits, it adds the
contribution of this residue to a small register called the
\emph{accumulator}, and it erases the residue.

\paragraph{Computing a residue.}
The residue $r_i(e)=\prod_{t}\Mwin{t}\bmod p_i$ is still a product of $K$
terms, and Gidney~\cite{Gid25} turns it into a sum with discrete logarithms
modulo $p_i$. Let $g_i$ be a generator of $\ZZ_{p_i}^*$, and let
$\log_{g_i}$ be the discrete logarithm modulo $p_i$ in base $g_i$, with values
in $\{0,\dots,p_i-2\}$. The primes are chosen so that they divide none of the multipliers
$\Mwin{t}$, whose logarithms are then defined, and we have
\begin{equation}
  r_i(e)=g_i^{S_i(e)}\bmod p_i
  \qquad\text{with}\qquad
  S_i(e)=\sum_{t=1}^{K}\log_{g_i}\bigl(\Mwin{t}\bigr).
  \label{eq:residue}
\end{equation}
Since $g_i$ has order $p_i-1$, the residue depends only on the remainder of
$S_i(e)$ modulo $p_i-1$. We write
\begin{equation}
  S_i(e)=q_i(e)(p_i-1)+\Sred_i(e)
  \qquad\text{with}\qquad
  0\le\Sred_i(e)<p_i-1 ,
  \label{eq:reduce}
\end{equation}
so that $r_i(e)=g_i^{\Sred_i(e)}\bmod p_i$.

\paragraph{The quantum algorithm.}
The sum $S_i(e)$ is kept in a register $S$, with $S_0(e)=0$. The accumulator
is a register $T$ of $\kappa$ qubits, which plays the role of the register
$T$ of Algorithm~\MS. After the first $i$ primes, it contains the sum
$\tilde V_i(e)$ of their truncated contributions to~\eqref{eq:rns-crt}, with
$\tilde V_0(e)=0$, and the final value $\tilde V(e)=\tilde V_{|P|}(e)$
approximates the most significant bits of $f(e)$,
whereas~\cite{CFS25} keeps the least significant ones. Together with the
masking of the accumulator~\cite{Gid25}, this approximation is the source of
the probability $\Pdev$ of Sect.~\ref{sec:post}. For each prime $p_i$, the
oracle applies the operator
\begin{equation*}
  O_i:\ket{e}_E\ket{S_{i-1}(e)}_S\ket{y+\tilde V_{i-1}(e)}_T\mapsto
  \ket{e}_E\ket{S_i(e)}_S\ket{y+\tilde V_i(e)}_T ,
\end{equation*}
where $y$ is the initial content of the accumulator. This operator consists of
the following six steps, with the names of~\cite{pappalardo2026}.
\begin{enumerate}
  \item $\SumUpdate_i$ moves the register $S$ from $S_{i-1}(e)$ to $S_i(e)$.
    For each window, it reads in a table the difference of its two logarithms
    and adds it to $S$.
  \item $\Reduce_i$ replaces $S_i(e)$ by its quotient $q_i(e)$ and its
    remainder $\Sred_i(e)$ of~\eqref{eq:reduce}. The quotient is kept so that this step is
    reversible.
  \item $\Exp_i$ computes the residue $r_i(e)$ in an auxiliary register of
    $\ell$ qubits.
  \item $\AccRes_i$ adds the contribution of $r_i(e)$ to the accumulator.
  \item $\Exp_i^{-1}$ undoes step~$3$, which erases the residue.
  \item $\Reduce_i^{-1}$ undoes step~$2$, which restores $S_i(e)$ for the next
    prime.
\end{enumerate}
The action of each step is given in the box below.

\begingroup
\leftskip=-8pt \rightskip=-8pt
\setlength{\linewidth}{\dimexpr\linewidth+16pt\relax}
\begin{algobox}[\centering]{Computation of $O_i$}
	\steplabels{\SumUpdate_i,\Reduce_i,\Exp_i,\AccRes_i,\Exp_i^{-1},\Reduce_i^{-1}}%
	For all $e \in \zo^{n_e}$ and all $y$,
	\begin{align*}
		\ket{e}\ket{S_{i-1}(e)}\ket{y+\tilde V_{i-1}(e)}
		& \stepto{\SumUpdate_i} \ket{e}\ket{S_{i}(e)}\ket{y+\tilde V_{i-1}(e)} \\
		& \stepto{\Reduce_i} \ket{e}\ket{q_i(e),\Sred_i(e)}\ket{y+\tilde V_{i-1}(e)} \\
		& \stepto{\Exp_i} \ket{e}\ket{q_i(e),\Sred_i(e)}\ket{r_i(e)}\ket{y+\tilde V_{i-1}(e)} \\
		& \stepto{\AccRes_i} \ket{e}\ket{q_i(e),\Sred_i(e)}\ket{r_i(e)}\ket{y+\tilde V_{i}(e)} \\
		& \stepto{\Exp_i^{-1}} \ket{e}\ket{q_i(e),\Sred_i(e)}\ket{y+\tilde V_{i}(e)} \\
		& \stepto{\Reduce_i^{-1}} \ket{e}\ket{S_i(e)}\ket{y+\tilde V_{i}(e)} .
	\end{align*}
\end{algobox}
\endgroup

After the last prime, one
more pass of the first step erases the register $S$, and the oracle has mapped
$\ket{e}_E\ket{0}_S\ket{y}_T$ to $\ket{e}_E\ket{0}_S\ket{y+\tilde V(e)}_T$.
Our algorithm keeps the same structure, with a phase in place of the fourth
step and of the accumulator (Sect.~\ref{sec:sp-yj}).
For RSA-2048, the parameters of~\cite[Table~5]{Gid25} are $s = 8$, windows of
$w_1 = 6$ bits, primes of $\ell = 21$ bits, an accumulator of $\kappa = 33$
qubits and a register $S$ of $\sigma = 32$ qubits, for which about $21\,000$
primes are needed.

\subsection{The Phase Oracle and Modulus Switching}
We now replace the computation of $f(a,b)$ by an ideal phase oracle. Quantum computations in the phase are fairly common, and have been applied to Shor's algorithm before the RNS framework, for example in~\cite{KY24}.

\begin{algobox}{Algorithm \PPA\ (Perfect Phase Accumulation)}
\begin{enumerate}
  \item Sample $z\leftarrow\ZZ_N$ uniformly.
  \item Construct the state
    \begin{equation*}
      \ket{\phi_z}=\frac{1}{\sqrt{Q_aQ_b}}\sum_{a,b}
      \omega_N^{z\cdot f(a,b)}\ket{a,b} .
    \end{equation*}
  \item Apply $\QFT_{Q_a}\otimes\QFT_{Q_b}$ on $E$ and measure it in the computational
    basis. Output the result $(j,k)$.
\end{enumerate}
\end{algobox}

\begin{proposition}
\label{prop:sp-ppa}
The output of \PPA\ has the same distribution as the output of \EH.
\end{proposition}

\begin{proof}
Recall that step~1 of \EH\ constructs the state
\begin{equation*}
  \ket{\psi}=\frac{1}{\sqrt{Q_aQ_b}}\sum_{a,b}\ket{a,b}_E\ket{f(a,b)}_F .
\end{equation*}
Let $\ket{\psi'}=(I_E\otimes\QFT_N)\ket\psi$. We have
\begin{equation*}
  \ket{\psi'}
  =\frac{1}{\sqrt{Q_aQ_bN}}\sum_{a,b,z}\omega_N^{z\cdot f(a,b)}\ket{a,b}\ket{z}
  =\sum_{z\in\ZZ_N}\frac{1}{\sqrt N}\ket{\phi_z}_E\ket{z}_F.
\end{equation*}
A unitary on $F$ does not change the reduced state on $E$, and the states
$\ket{z}$ of $F$ are orthonormal, so
\begin{equation*}
  \Tr_F\bigl(\kb{\psi}\bigr)=\Tr_F\bigl(\kb{\psi'}\bigr)
  =\frac1N\sum_{z\in\ZZ_N}\kb{\phi_z}.
\end{equation*}
The left-hand side is the state of $E$ after step~2 of \EH, and the
right-hand side is the state of $E$ after step~2 of \PPA. Step~3 is the same
in both algorithms and is applied to the same reduced density matrix, so the output distribution of the two algorithms is exactly the same. \qed
\end{proof}

We now switch the modulus $N$ to a much larger one, as in~\cite{CFS25},
which will allow us to use the same operations as the RNS oracle of
Sect.~\ref{sec:rns}. We keep the notation of that section, where $e=(a,b)$ is
the content of the register $E$ and where the product $\Vbar(e)$
of~\eqref{eq:sp-vbar} satisfies $\Vbar(e)\equiv f(e)\pmod N$ and
$0<\Vbar(e)<N^K$. The new modulus is the product $L$ of the primes of $P$.
Instead of the condition $L\ge N^K$ of
Sect.~\ref{sec:rns}, we ask for slightly more, namely $L>2^{\eta}N^{K}$ for a
precision parameter $\eta$.

\begin{algobox}{Algorithm \RNSPA\ (RNS Phase Accumulation)}
\begin{enumerate}
  \item Sample $z\leftarrow\ZZ_N$ uniformly and let
    $c_z=\lfloor\frac{zL}{N}\rceil$.
  \item Construct the state
    \begin{equation*}
      \ket{\widetilde\phi_z}=\frac{1}{\sqrt{Q_aQ_b}}\sum_{e}
      \omega_L^{c_z\cdot\Vbar(e)}\ket{e} .
    \end{equation*}
  \item Apply $\QFT_{Q_a}\otimes\QFT_{Q_b}$ on $E$ and measure it in the computational
    basis. Output the result $(j,k)$.
\end{enumerate}
\end{algobox}

\begin{proposition}
\label{prop:sp-rnspa}
The output distribution of \RNSPA\ is at total variation distance at most
$\pi2^{-\eta}$ from the output distribution of \EH.
\end{proposition}

\begin{proof}
Fix $z$, and write $c_z=\frac{zL}{N}+\nu_z$ with $|\nu_z|\le\frac12$. Since
$\Vbar(e)\equiv f(e)\pmod N$, we have, for every $e$,
\begin{equation*}
  \omega_L^{c_z\cdot\Vbar(e)}= \omega_L^{\frac{zL\Vbar(e)}{N}}\omega_L^{\nu_z\Vbar(e)} = \omega_N^{z\cdot f(e)}\,e^{i\theta_e}
  \quad\text{with}\quad\theta_e=\frac{2\pi\nu_z\Vbar(e)}{L}.
\end{equation*}
Since $0<\Vbar(e)<N^K<2^{-\eta}L$ and $|\nu_z|\le\frac12$, we have
$|\theta_e|\le\pi2^{-\eta}$ for every $e$. We can assume that $\eta\ge1$,
since otherwise $\pi2^{-\eta}>1$ and there is nothing to prove. Since the
modulus of a complex number is at least its real part,
\begin{equation*}
  \bigl|\braket{\phi_z|\widetilde\phi_z}\bigr|
  =\Bigl|\frac{1}{Q_aQ_b}\sum_{e}e^{i\theta_e}\Bigr|
  \ge\frac{1}{Q_aQ_b}\sum_{e}\cos(\theta_e)
  \ge\cos\bigl(\pi2^{-\eta}\bigr) .
\end{equation*}
The trace distance between the two pure states is therefore
$\sqrt{1-|\braket{\phi_z|\widetilde\phi_z}|^2}
\le\sin\bigl(\pi2^{-\eta}\bigr)\le\pi2^{-\eta}$.
Step~3 applies the same unitary and the same measurement to both states, so
for each $z$ the outputs of \PPA\ and \RNSPA\ are at total variation
distance at most $\pi2^{-\eta}$. This still holds on average over
$z$, and we conclude with Proposition~\ref{prop:sp-ppa}. \qed
\end{proof}

We typically take $\eta=20$, which costs about one more prime of $21$ bits and
gives a distance of at most $3\times10^{-6}$. This distance does not tell
which shots deviate, so they cannot be discarded. However, a post-processing
only sees the outputs of its shots, so its probability of success changes by
at most the number of these shots times this distance, which is negligible here. In order
to compare with~\cite{Gid25}, we still count this distance as the probability
$\Pdev$ that a shot fails in~\eqref{eq:shots}, as~\cite{Gid25} does for the
deviation of its accumulator. Our implementation adds $10^{-4}$ to it, because of the
precision of its rotations (Sect.~\ref{sec:sp-yj}), and the total remains well
below the value $\Pdev\approx1.25\,\%$ given in Sect.~\ref{sec:post} for the
truncated and masked accumulator.

\subsection{Phase Oracle Decomposition via RNS}
\label{sec:sp-decomp}

In step~2 of \RNSPA, the state $\ket{\widetilde\phi_z}$ is obtained from the
uniform superposition $\frac{1}{\sqrt{Q_aQ_b}}\sum_e\ket{e}$ by applying the
phase $\omega_L^{c_z\cdot\Vbar(e)}$ to each $\ket{e}$. Our goal is now to
implement this phase oracle
\begin{equation*}
	U : \ket{e}_E \mapsto \omega_L^{c_z \cdot \Vbar(e)} \ket{e}_E
\end{equation*}
for a randomly chosen $z \in \ZZ_N$, with $c_{z} = \lfloor \frac{zL}{N}\rceil$. All the operators that we define from now on depend on $z$, and we omit this dependence in their notation.
The reason why we switched to the modulus $L = \prod_{i = 1}^{|P|} p_i$ is that this operator can be decomposed into smaller phase oracles that only depend on the values $\Vbar(e) \bmod p_i$. Recall that
$r_i(e)=\Vbar(e)\bmod p_i$ and that, in~\eqref{eq:rns-crt}, $u_i$ is
$\frac{L}{p_i}$ times $(L/p_i)^{-1}\bmod p_i$, so that
$\omega_L^{u_i}=\omega_{p_i}^{(L/p_i)^{-1}}$. By~\eqref{eq:rns-crt}, we then have
\begin{equation}
	\omega_L^{c_z \cdot \Vbar(e)} = \prod_{i=1}^{|P|}\omega_{p_i}^{\mu_{z,i}\,r_i(e)}
	\quad\text{with}\quad \mu_{z,i}=c_z\,(L/p_i)^{-1}\bmod p_i .
	\label{eq:decomp-target}
\end{equation}
We thus define, for $1 \le i \le |P|$, the operator
\begin{equation*}
	U_i : \ket{e} \mapsto \omega_{p_i}^{\mu_{z,i}\,r_i(e)} \ket{e} ,
\end{equation*}
which acts on the register $E$ only. From~\eqref{eq:decomp-target}, we immediately have
\begin{equation*}
	U = U_{|P|} U_{|P|-1} \dots U_1.
\end{equation*}

\paragraph{Implementation with the register $S$.}
\label{sec:sp-impl}
The algorithm does not apply the operators $U_i$ in this form. As in Sect.~\ref{sec:rns}, we keep the sum of the logarithms in a register $S$ that is only erased at the end of the computation. Our goal is to implement the operator
\begin{equation*}
	Y : \ket{e}_E\ket{0}_S \mapsto \omega_L^{c_z \cdot \Vbar(e)} \ket{e}_E\ket{0}_S,
\end{equation*}
which applies $U$ on $E$ and returns the register $S$ to $\ket{0}$. Recall the sum $S_i(e)$ of~\eqref{eq:residue}, with $S_0(e) = 0$ and $r_i(e)=g_i^{S_i(e)}\bmod p_i$. For $1 \le i \le |P|$, we define the operator
\begin{equation*}
	Y_i : \ket{e}\ket{S_{i-1}(e)} \mapsto \omega_{p_i}^{\mu_{z,i}\,r_i(e)} \ket{e} \ket{S_i(e)}.
\end{equation*}
It applies $U_i$ on $E$, and moves the register $S$ from $S_{i-1}(e)$ to $S_i(e)$. We finally define the operator
\begin{equation*}
	\Unc : \ket{e}\ket{S_{|P|}(e)} \mapsto \ket{e}\ket{0},
\end{equation*}
which erases the register $S$ at the end of the computation. By~\eqref{eq:decomp-target}, we have
\begin{equation*}
	Y = \Unc \cdot Y_{|P|} Y_{|P|-1} \dots  Y_1.
\end{equation*}

\subsection{Decomposition of Each $Y_i$}
\label{sec:sp-yj}
Each $Y_i$ consists of the six steps of the RNS oracle of Sect.~\ref{sec:rns}, except for the fourth one. Where the residue was added to the accumulator, the step $\Phase_i$ applies the phase $\omega_{p_i}^{\mu_{z,i}r_i(e)}$, and it only acts on the register that contains the residue. We keep the notation and the numbering of the steps of that section.

\begin{algobox}[\centering]{Computation of $Y_i$}
	\steplabels{\SumUpdate_i,\Reduce_i,\Exp_i^{-1},\Reduce_i^{-1}}%
	For all $e \in \zo^{n_e}$,
	\begin{align*}
		\ket{e}\ket{S_{i-1}(e)} & \stepto{\SumUpdate_i} \ket{e}\ket{S_{i}(e)} \\
		& \stepto{\Reduce_i} \ket{e}\ket{q_i(e),\Sred_i(e)} \\
		& \stepto{\Exp_i} \ket{e}\ket{q_i(e),\Sred_i(e)}\ket{r_i(e)} \\
		& \stepto{\Phase_i} \omega_{p_i}^{\mu_{z,i} r_i(e)}\, \ket{e}\ket{q_i(e),\Sred_i(e)}\ket{r_i(e)} \\
		& \stepto{\Exp_i^{-1}} \omega_{p_i}^{\mu_{z,i} r_i(e)}\, \ket{e}\ket{q_i(e),\Sred_i(e)} \\
		& \stepto{\Reduce_i^{-1}} \omega_{p_i}^{\mu_{z,i} r_i(e)}\, \ket{e}\ket{S_i(e)} \\ \\
		& \stepmid{=} Y_i\bigl(\ket{e}\ket{S_{i-1}(e)}\bigr).
	\end{align*}
\end{algobox}

Apart from step~$4$, each of these steps is realized with the corresponding subroutine of~\cite{pappalardo2026}, which follows~\cite{Gid25}. In step~$1$, the word that is read in the table for each window is added to the register $S$, and the qubits that contain it are then measured in the $X$ basis. Step~$2$ is a long division in binary, and step~$3$ is an exponentiation with windows of $w_3$ bits. In step~$4$, the residue receives the phase through one rotation on each of its $\ell$ qubits. The operator $\Unc$ is one more pass of step~$1$. Finally, the Fourier transform of $E$ is applied one qubit at a time~\cite{GN96}, which takes $n_e$ more rotations.

We apply each rotation with the mixing with fallback method of~\cite{Kli23}, which uses $T$ gates. The precision of the rotations is chosen so that the output distribution of a shot is at total variation distance at most $\pi2^{-\eta}+10^{-4}$ from that of \EH{} (Corollary~\ref{cor:cost-rot-t} in Appendix~\ref{sec:cost-rot}). All the other operations are made of Toffoli gates, Clifford gates and measurements, and, as in~\cite{Gid25}, we do not count the Clifford gates and the measurements.

\begin{remark}
In practice, some of the operations above use auxiliary registers that are then freed by a measurement, and this measurement creates a phase that depends on $e$ and on its outcome. These phases are removed later in the algorithm, exactly as in~\cite{Gid25,pappalardo2026}, with operations that are called $\Phaseup$ there. We omit these phases in our description in order to keep it simple, but the operations that remove them are counted in all our estimates (Appendix~\ref{sec:details}).
\end{remark}

\subsection[Cost Estimates]{Cost Estimates with the Parameters of~\cite{Gid25}}
\label{sec:cost-ab}\label{sec:cost-abparam}

We now give the cost of this algorithm for RSA-2048, with $n = 2\,048$ and $m = 1\,024$, and we compare it with the algorithm of~\cite{Gid25}. To this end, we take the parameters of~\cite[Table~5]{Gid25}, namely $s = 8$, which gives $n_e = 1\,280$, windows of $w_1 = 6$ bits, which gives $K = 214$, windows of $w_3 = 3$ bits in the exponentiation, primes of $\ell = 21$ bits, and a register $S$ of $\sigma = \ell+\lceil\log_2 n_e\rceil = 32$ qubits. We also take $\eta = 20$. The two costs are given in Table~\ref{tab:cost-ab}.

\begin{table}[ht]
	\centering
	\caption{Cost for RSA-2048 with the parameters of~\cite{Gid25} ($s = 8$, $w_1 = 6$, $w_3 = 3$, primes of $21$ bits, register $S$ of $32$ qubits), for the algorithm of~\cite{Gid25}, counted with the same conventions and on the same primes as ours, and for our algorithm. The numbers of $T$ gates are rounded up.}
	\label{tab:cost-ab}
	\begin{tabular}{@{}l@{\qquad}r@{\qquad}r@{}}
		\toprule
		& \cite{Gid25} & This work \\
		\midrule
		Number of primes $|P|$ & $20\,982$ & $20\,982$ \\
		\midrule
		Toffoli gates per shot & $7.13\times10^{8}$ & $7.00\times10^{8}$ \\
		\quad Step $1$, $\Unc$ and $\Phaseup$ & $3.95\times10^{8}$ & $3.95\times10^{8}$ \\
		\quad Steps $2$ and $6$ & $0.19\times10^{8}$ & $0.19\times10^{8}$ \\
		\quad Steps $3$ and $5$ & $2.86\times10^{8}$ & $2.86\times10^{8}$ \\
		\quad Accumulation of the residues & $0.13\times10^{8}$ & -- \\
		$T$ gates per shot & -- & $0.10\times10^{8}$ \\
		\midrule
		Qubits & $1\,432$ & $1\,398$ \\
		Shots & $9.2$ & $9.1$ \\
		Expected Toffoli gates & $6.56\times10^{9}$ & $6.37\times10^{9}$ \\
		Expected $T$ gates & -- & $0.09\times10^{9}$ \\
		\bottomrule
	\end{tabular}
\end{table}

The column of~\cite{Gid25} is our count of its algorithm, since~\cite[Table~5]{Gid25} only reports $1\,399$ logical qubits, $9.2$ shots and $6.5\times10^{9}$ Toffoli gates. We count its Toffoli gates with the formulas of Appendix~\ref{sec:details} on the same primes as ours, plus the accumulation of the residues as in~\cite{pappalardo2026}. Its qubits are those of the largest row of~\cite[Table~4]{Gid25}, which includes the auxiliary qubits of the addition into the accumulator as our count does, whereas the published $1\,399$ qubits do not.

With the same parameters, our algorithm uses $1\,398$ qubits, which is $34$ fewer than this count of~\cite{Gid25}. In~\cite{Gid25}, the largest number of qubits, which is $n_e+3\kappa+2\ell+11 = 1\,432$, is reached when a residue is added to the accumulator. This addition uses the accumulator of $\kappa = 33$ qubits, a table word of the same size and the auxiliary qubits of the addition. Our algorithm has neither this register nor this addition, and its largest number of qubits is reached in steps~$3$ and~$5$, which use $4\ell+2$ auxiliary qubits, for a total of $n_e+\sigma+4\ell+2 = 1\,398$. As for the Toffoli gates, the two algorithms are counted on the same $20\,982$ primes, which are the largest primes of $21$ bits. The difference of $1.3\times10^{7}$ per shot is therefore the cost of the accumulation of the residues, which our algorithm removes. For a given modulus, the primes that divide one of the multipliers have to be skipped. Heuristically, this concerns about $145$ of these primes and increases $|P|$ by at most one, which does not change the costs of Table~\ref{tab:cost-ab} (Appendix~\ref{sec:cost-check}). Note that the only condition on the product of our primes is $L > 2^{\eta}N^{K}$, and that we do not need the additional condition of~\cite[Eq.~(17)]{Gid25} on $L \bmod N$. In return, our rotations cost $9.4\times10^{6}$ $T$ gates per shot, which is about $21.3$ of them for each rotation. Our number of shots is given by~\eqref{eq:shots} with $\Pdev = \pi2^{-\eta}+10^{-4}$. For~\cite{Gid25}, we take the $9.2$ shots that it reports.

\section{Pre-Processing}
\label{sec:pre}

Here, we show how to confine $p+q$ to a short interval that is computable from $N$ alone, which shortens the exponent $d$ of the discrete logarithm instance by several bits. Our first idea is to use the fact that deployed RSA moduli are more constrained than arbitrary $n$-bit integers. Then, depending on the residues of $N$ modulo $8$ and modulo $3$, we show how this can give additional information about $p+q$. 

As an additional result, we also show that a single random base $g$ used in the discrete logarithm suffices for the whole computation, meaning that we never have to start the computation again with a different $g$, except with overwhelmingly small probability. 

We performed a numerical analysis of these improvements. For RSA-2048, they save $11.4$ logical qubits on average on FIPS~186-5 keys, and $11.2$ on keys collected from Certificate Transparency logs. 

\subsection{Real-World Moduli}
\label{sec:rw}

Let $n$ be even.
We model key generation as drawing $p$ and $q$ independently and uniformly among the primes of an interval $[\alpha2^{n/2},2^{n/2})$.
Three values of $\alpha$ are in use~\cite{SNS+16}.
FIPS~186-5 requires both $p$ and $q$ to exceed $\sqrt2\,2^{n/2-1}$, that is $\alpha=1/\sqrt2$, together with $\lvert p-q\rvert>2^{n/2-100}$.
The older convention of setting the two top bits of each prime, which we call \emph{two-top-bits primes}, gives $\alpha=3/4$.
Knowing only that both primes have $n/2$ bits gives $\alpha=1/2$.
In the first two cases $N$ has exactly $n$ bits.
We call $N$ \emph{admissible} for $\alpha$ if $N=pq$ with $p$ and $q$ prime in $[\alpha2^{n/2},2^{n/2})$.

All three occur on the web.
We fit them to $3\times10^5$ RSA-2048 moduli from Certificate Transparency logs (Fig.~\ref{fig:real-keys} in Sect.~\ref{sec:pre-sota}, and Appendix~\ref{sec:numerics}).
About $36\,\%$ of the keys follow $\alpha=1/\sqrt2$, $60\,\%$ follow $\alpha=3/4$ and $3\,\%$ follow $\alpha=1/2$.
Since $3/4>1/\sqrt2$, every bound proved for $\alpha=1/\sqrt2$ also holds for keys with $\alpha=3/4$.

\subsection{A Window for the Logarithm}
\label{sec:window}

The registers of Sect.~\ref{sec:core} are sized by a public bound $d<2^m$ on the logarithm $d=(p+q-2)/2$.
Section~\ref{sec:sdl} takes $m=n/2$, which only uses $p,q<2^{n/2}$. We first show how to use the constraint $p,q \in [\alpha2^{n/2},2^{n/2})$.

\begin{lemma}[Window for $p+q$]
\label{lem:sum-window}
Let $N=pq$ with $\alpha2^{n/2}\le p\le q<2^{n/2}$ for some $\alpha\in(0,1)$, and let $p_0=\max\bigl(\alpha2^{n/2},N/2^{n/2}\bigr)$.
Then
\begin{equation}
  p+q\in[W_-,W_+]
  \qquad\text{with}\qquad
  W_-=2\sqrt N
  \quad\text{and}\quad
  W_+=p_0+\frac{N}{p_0}.
  \label{eq:sum-window}
\end{equation}
Additionally, with $x_N=N/2^n$, the width of this interval is
\begin{equation}
  W_+-W_-=2^{n/2}\cdot
  \begin{cases}
    (\sqrt{x_N}-\alpha)^2/\alpha & \text{if } x_N\le\alpha,\\[2pt]
    (1-\sqrt{x_N})^2 & \text{if } x_N\ge\alpha.
  \end{cases}
  \label{eq:window-x}
\end{equation}
In particular,
\begin{equation*}
  W_+-W_-\le(1-\sqrt\alpha)^2\,2^{n/2}.
\end{equation*}
\end{lemma}

\begin{proof}
We have $(p+q)^2=4N+(p-q)^2\ge4N$, so $p+q\ge2\sqrt N=W_-$.
For the upper bound, we have $p\ge\alpha2^{n/2}$ and $p=N/q>N/2^{n/2}$, so $p\ge p_0$.
The function $t\mapsto t+N/t$ is decreasing on $(0,\sqrt N\,]$ and $p_0\le p\le\sqrt N$, so $p+q=p+N/p\le p_0+N/p_0=W_+$.

The two bounds differ by $W_+-W_-=(\sqrt N-p_0)^2/p_0$, where $\sqrt N=\sqrt{x_N}\,2^{n/2}$.
If $x_N\le\alpha$, then $p_0=\alpha2^{n/2}$ and this difference is $2^{n/2}(\sqrt{x_N}-\alpha)^2/\alpha$, which increases with $x_N$.
If $x_N\ge\alpha$, then $p_0=x_N2^{n/2}$ and this difference is $2^{n/2}(1-\sqrt{x_N})^2$, which decreases with $x_N$.
This is~\eqref{eq:window-x}, and in both cases the difference is at most its value at $x_N=\alpha$, which is $(1-\sqrt\alpha)^2\,2^{n/2}$.
\qed
\end{proof}

Since $d=(p+q)/2-1$, Lemma~\ref{lem:sum-window} puts $d$ in a known interval of width $(W_+-W_-)/2$, which is at most $2^{n/2-\Gamma(\alpha)}$, where
\begin{equation}
  \Gamma(\alpha)=\log_2\frac{2}{(1-\sqrt\alpha)^2}.
  \label{eq:gain}
\end{equation}
For FIPS~186-5 keys, $\Gamma(1/\sqrt2)=6.30$, which means we get in the worst case $6$ additional bits of information.  

\subsection{More Bits from the Residue of $p+q$}
\label{sec:congruence}

The window constrains $p+q$ by its size.
So far we have only used that $p+q\equiv0\pmod2$, which holds because $p$ and $q$ are large  primes and are odd.
The residues of $N$ modulo $8$ and modulo $3$ give the following additional information on $p+q$.
\begin{equation}
  \begin{array}{@{}c@{\qquad\qquad}c@{}}
  \begin{array}[t]{@{}c@{\quad}c@{}}
    \toprule
    N\bmod8 & p+q\\
    \midrule
    1 & 2\bmod4\\
    5 & 2\bmod4\\
    3 & 4\bmod8\\
    7 & 0\bmod8\\
    \bottomrule
  \end{array}
  &
  \begin{array}[t]{@{}c@{\quad}c@{}}
    \toprule
    N\bmod3 & p+q\\
    \midrule
    1 & 1\text{ or }2\bmod3\\
    2 & 0\bmod3\\
    \bottomrule
  \end{array}
  \end{array}
  \label{eq:congruence}
\end{equation}
The right table holds because $p$ and $q$ are not divisible by $3$, so their product is $2$ modulo $3$ only when one of them is $1$ modulo $3$ and the other is $2$ modulo $3$, hence their sum is a multiple of $3$. The left table follows from the identity
\begin{equation*}
  p+q=N+1-(p-1)(q-1).
\end{equation*}
Since $p$ and $q$ are odd, $2$ divides $p-1$ and $q-1$, so $4$ divides $(p-1)(q-1)$ and $p+q\equiv N+1\pmod4$.
When $N\equiv1\pmod4$, this gives $p+q\equiv2\pmod4$, which is the first two rows.
When $N\equiv3\pmod4$, $p$ and $q$ cannot both be $3$ modulo $4$, so $4$ divides $p-1$ or $q-1$, and $8$ divides $(p-1)(q-1)$.
We then have
\begin{equation*}
  p+q\equiv N+1\pmod8,
\end{equation*}
which is $4$ when $N\equiv3\pmod8$ and $0$ when $N\equiv7\pmod8$.

The left table fixes $p+q$ modulo $2^{\nu+1}$ and the right table fixes it modulo $3^\mu$, where
\begin{equation}
  \nu=
  \begin{cases}
    1 & \text{if } N\equiv1\pmod4,\\
    2 & \text{if } N\equiv3\pmod4,
  \end{cases}
  \qquad\text{and}\qquad
  \mu=
  \begin{cases}
    0 & \text{if } N\equiv1\pmod3,\\
    1 & \text{if } N\equiv2\pmod3.
  \end{cases}
  \label{eq:nu-mu}
\end{equation}
In both tables, the residue of $p+q$ that is fixed is the residue of $N+1$.
With $\beta=2^\nu3^\mu$, the two tables together give
\begin{equation}
  p+q\equiv N+1\pmod{2\beta}.
  \label{eq:sum-mod}
\end{equation}
We now show how to use the information of the reduced window and of the residues of $N$ to transform the discrete logarithm instance into another one with smaller exponent.

\begin{proposition}[A shorter discrete logarithm instance]
\label{prop:congruence}
Let $N=pq$ be as in Lemma~\ref{lem:sum-window} and let $W_-\le p+q\le W_+$ be the bounds of this lemma.
Let $\beta=2^\nu3^\mu$ with $\nu$ and $\mu$ given by~\eqref{eq:nu-mu}, and let $c=(N+1)\bmod2\beta$.
Let
\begin{equation}
  d_{\min}=\Bigl\lceil\frac{W_--c}{2\beta}\Bigr\rceil
  \qquad\text{and}\qquad
  d_{\max}=\Bigl\lfloor\frac{W_+-c}{2\beta}\Bigr\rfloor.
  \label{eq:window-ends}
\end{equation}
Finally, let $(g,x)$ be the output of Algorithm \textsf{PRE}, and let
\begin{equation*}
  \tilde g=g^{\beta}\bmod N
  \qquad\text{and}\qquad
  \tilde x=x\cdot g^{-(c-2)/2-\beta d_{\min}}\bmod N.
\end{equation*}
Then there is an integer $\tilde d$ with $0\le\tilde d\le d_{\max}-d_{\min}$ such that
\begin{equation}
  p+q=2\beta\,(d_{\min}+\tilde d)+c
  \qquad\text{and}\qquad
  \tilde x=\tilde g^{\,\tilde d}\bmod N.
  \label{eq:sum-dtilde}
\end{equation}
\end{proposition}

\begin{proof}
By~\eqref{eq:sum-mod}, we have $p+q\equiv N+1\equiv c\pmod{2\beta}$, so the quotient $(p+q-c)/(2\beta)$ is an integer.
By Lemma~\ref{lem:sum-window}, it lies between $(W_--c)/(2\beta)$ and $(W_+-c)/(2\beta)$, and so between $d_{\min}$ and $d_{\max}$.
We let $\tilde d=(p+q-c)/(2\beta)-d_{\min}$, which satisfies $0\le\tilde d\le d_{\max}-d_{\min}$ and the first equality of~\eqref{eq:sum-dtilde}.

For the second equality, $c$ is even because $N+1$ and $2\beta$ are even, so $(c-2)/2$ is an integer, and the first equality gives $d=(p+q-2)/2=\beta\,(d_{\min}+\tilde d)+(c-2)/2$.
Since $x=g^{d}\bmod N$ by~\eqref{eq:x}, we obtain $\tilde x=g^{\beta\tilde d}\bmod N=\tilde g^{\,\tilde d}\bmod N$.
\qed
\end{proof}

The proposition also holds with $(\beta,c)=(1,2)$, which only uses that $p+q$ is even and corresponds to the window alone.
The integers $\beta$, $c$, $d_{\min}$ and $d_{\max}$ are computed from $N$ and $\alpha$, and in practice we compute $\tilde x$ directly as $g^{(N+1-c)/2-\beta d_{\min}}\bmod N$.

\begin{corollary}
\label{cor:shorter}
If Algorithm \textsf{PRE} outputs the instance $(\tilde g,\tilde x)$ of Proposition~\ref{prop:congruence} instead of $(g,x)$, then the logarithm to find is $\tilde d$, and it satisfies $0\le\tilde d<2^{\tilde m}$ with
\begin{equation*}
  \tilde m=\bigl\lceil\log_2(d_{\max}-d_{\min}+1)\bigr\rceil\;\le\;m-\bigl\lfloor\Gamma(\alpha)+\log_2\beta\bigr\rfloor.
\end{equation*}
\end{corollary}

\begin{proof}
Proposition~\ref{prop:congruence} gives $\tilde x=\tilde g^{\,\tilde d}\bmod N$ and $0\le\tilde d\le d_{\max}-d_{\min}<2^{\tilde m}$.
For the bound on $\tilde m$, Lemma~\ref{lem:sum-window} gives $d_{\max}-d_{\min}\le(W_+-W_-)/(2\beta)\le2^{m-\Gamma(\alpha)}/\beta$.
For the values of $\alpha$ of Sect.~\ref{sec:rw}, $\Gamma(\alpha)+\log_2\beta$ is not an integer, so this bound is strictly smaller than $2^{m-\lfloor\Gamma(\alpha)+\log_2\beta\rfloor}$, and the integer $d_{\max}-d_{\min}+1$ is at most $2^{m-\lfloor\Gamma(\alpha)+\log_2\beta\rfloor}$.
\qed
\end{proof}

For FIPS~186-5 keys, $\Gamma(\alpha)=6.30$ and $\beta\in\{2,4,6,12\}$, so the logarithm loses $7$ to $9$ bits for every modulus, depending on $N\bmod12$, against $6$ bits for the window alone.
The algorithm of Sect.~\ref{sec:core} runs unchanged on $(\tilde g,\tilde x)$ with $(\tilde m,\tilde\tau_s)$ in place of $(m,\tau_s)$, where $\tilde\tau_s=\lceil\tilde m/s\rceil$, and we recover $p+q$ from $\tilde d$ with~\eqref{eq:sum-dtilde}.
The value $\tilde d=0$, which~\cite{EH17} excludes, is tested classically before any shot, and so is $\tilde d=2^{\tilde m-1}$, which the centering of Sect.~\ref{sec:post-treatment} sends to $0$.
The exponent register has $n_e=m+2\tau_s$ qubits, so each bit removed from $m$ saves about $1+2/s$ of them, and Table~\ref{tab:window} gives the sizes that we obtain.

These values hold for every modulus.
For a given $N$, the window is often narrower than the bound of Lemma~\ref{lem:sum-window}, since its width is given by~\eqref{eq:window-x}.
We look at the gain that this brings over the distribution of $N$ in Sect.~\ref{sec:pre-sota}.

\begin{table}[t]
  \centering
  \caption{Guaranteed size $n_e$ of the exponent register for RSA-2048 with $s=8$, and qubits saved with respect to $n_e=1\,280$ ($m=1\,024$). The window gain $\Gamma(\alpha)$ is~\eqref{eq:gain}. The congruence divides the window by $\beta=2^\nu3^\mu$, which depends on $N\bmod12$, with $\nu=1$ for $N\equiv1\pmod4$, $\nu=2$ for $N\equiv3\pmod4$, and $\mu=1$ for $N\equiv2\pmod3$. The qubits saved depend on where $\tilde m$ falls with respect to the multiples of $s$, so classes with close gains can differ by $3$ qubits. All values hold for \emph{every} admissible $N$.}
  \label{tab:window}
  \small
  \setlength{\tabcolsep}{2.5pt}
  \begin{tabular}{@{}lrrrrrrr@{}}
    \toprule
    & & & \multicolumn{5}{c}{$n_e$ (qubits saved)}\\
    \cmidrule(l){4-8}
    & & & & \multicolumn{4}{c}{$N\bmod12$}\\
    \cmidrule(l){5-8}
    Key generation & $\alpha$ & $\Gamma(\alpha)$ & window & $1$ & $5$ & $7$ & $11$\\
    \midrule
    only $n/2$-bit primes & $1/2$      & $4.54$ & $1\,276$ ($4$) & $1\,275$ ($5$) & $1\,273$ ($7$)  & $1\,274$ ($6$)  & $1\,270$ ($10$)\\
    FIPS~186-5            & $1/\sqrt2$ & $6.30$ & $1\,274$ ($6$) & $1\,273$ ($7$) & $1\,270$ ($10$) & $1\,270$ ($10$) & $1\,269$ ($11$)\\
    two top bits set      & $3/4$      & $6.80$ & $1\,274$ ($6$) & $1\,273$ ($7$) & $1\,269$ ($11$) & $1\,270$ ($10$) & $1\,268$ ($12$)\\
    \bottomrule
  \end{tabular}
\end{table}

\subsection{One Base for the Whole Computation}
\label{sec:one-g}

The target, the multipliers, the RNS basis and the logarithm tables all depend on $\tilde g$.
The usual prescription, recalled in Sect.~\ref{sec:post}, draws a fresh base after a failed attempt, which discards all shots and recomputes these tables.
We show that a single base suffices.

\begin{definition}[Sound base]
A base $g\in\ZZ_N^\ast$ is \emph{sound} if its order $r=\ord_N(g)$ satisfies condition~\eqref{eq:order-cond} for the registers in use, that is $r\ge2^{\tilde\tau_s+\tilde m}+2^{\tilde\tau_s}\tilde d$.
\end{definition}

Under~\eqref{eq:order-cond}, the output distribution of the ideal oracle depends on $\tilde d$ and on the register sizes, but not on $g$.
Soundness depends only on how far $r$ falls below the Carmichael exponent $\lambda(N)$.
We measure this by the \emph{index} $\rho=\lambda(N)/r$, an integer since $r$ divides $\lambda(N)$.
We also write $h_N=\gcd(p-1,q-1)$, so that $\varphi(N)=h_N\,\lambda(N)$ and $r=\varphi(N)/(h_N\rho)$.
The ratio $\varphi(N)/r$ of Sect.~\ref{sec:core} is then $h_N\rho$.

\begin{lemma}[Index of a random base]
\label{lem:index}
Let $p\neq q$ be odd primes, $N=pq$, and let $g$ be uniform in $\ZZ_N^\ast$.
Then $\Pr[t\mid\rho]\le1/t$ for every divisor $t$ of $\lambda(N)$.
Consequently, for every $B\ge1$,
\begin{equation*}
  \Pr\bigl[\rho>B\bigr]\le\sum_{\substack{t\mid\lambda(N)\\ t>B}}\frac1t<\frac{\ndiv(\lambda(N))}{B},
\end{equation*}
where $\ndiv(M)$ is the number of divisors of $M$.
\end{lemma}

\begin{proof}
Write $\lambda=\lambda(N)$ and let $t$ divide $\lambda$.
Then $t\mid\rho$ holds if and only if $r\mid\lambda/t$, that is $g^{\lambda/t}=1$.
The groups $\ZZ_p^\ast$ and $\ZZ_q^\ast$ are cyclic.
By the Chinese remainder theorem, $g^{\lambda/t}=1$ therefore has $\gcd(\lambda/t,p-1)\gcd(\lambda/t,q-1)$ solutions.
We compare this number with $(p-1)(q-1)/t$ one prime at a time.
Fix a prime, and let $a$, $b$ and $u$ be its exponents in $p-1$, $q-1$ and $t$.
By symmetry assume $a\ge b$, so that its exponent in $\lambda/t$ is $a-u$.
Its exponent in the number of solutions is $\min(a,a-u)+\min(b,a-u)\le a+b-u$.
Multiplying over the primes gives $\Pr[t\mid\rho]\le1/t$.
Finally, $\rho$ is a divisor of $\lambda$, so $\Pr[\rho>B]$ is the sum of $\Pr[\rho=t]\le\Pr[t\mid\rho]$ over the divisors $t>B$ of $\lambda$.
There are at most $\ndiv(\lambda)$ such terms, each below $1/B$.
\qed
\end{proof}

\begin{corollary}[A random base is sound]
\label{cor:order}
Let $N$ have $n\ge6$ bits, let $g$ be uniform in $\ZZ_N^\ast$, and let $\tilde g=g^{\beta}$.
For registers of sizes $(\tau_s,m)$ and a logarithm below $2^m$, the base $\tilde g$ is unsound with probability at most
\begin{equation*}
  \delta_N=\gcd\bigl(\beta,\lambda(N)\bigr)\,\ndiv(\lambda(N))\,h_N\,2^{-(n-\tau_s-m-3)}.
\end{equation*}
\end{corollary}

\begin{proof}
The right-hand side of~\eqref{eq:order-cond} is below $2^{\tau_s+m+1}$.
Moreover $\varphi(N)=N-(p+q-1)\ge2^{n-2}$, so $r\ge2^{n-2}/(h_N\rho)$.
It is therefore enough that $\rho\le2^{n-\tau_s-m-3}/h_N$.
Write $\gamma=\gcd(\beta,\lambda(N))$.
Since $\ord_N(g)$ divides $\lambda(N)$, we have $\gcd(\beta,\ord_N(g))\le\gamma$.
Hence $\ord_N(\tilde g)\ge\ord_N(g)/\gamma$, and the index of $\tilde g$ is at most $\gamma$ times that of $g$.
Lemma~\ref{lem:index}, applied to $g$ with $B=2^{n-\tau_s-m-3}/(\gamma h_N)$, bounds the failure probability by $\ndiv(\lambda(N))/B=\delta_N$.
\qed
\end{proof}

For RSA-2048 with the registers of Sect.~\ref{sec:core} ($s=8$, $\tau_s=128$, $m=1\,024$), we have $n-\tau_s-m-3=893$, and the reduced registers of Sect.~\ref{sec:congruence} only make this exponent larger.
The bound $\log_2\ndiv(M)\le1.5379\ln M/\ln\ln M$ of~\cite{NR83} gives $\ndiv(\lambda(N))<2^{301}$ for every RSA-2048 modulus, and we have $\gcd(\beta,\lambda(N))\le12$.
The only heuristic input is $h_N$.
Heuristically, $h_N\le2^{60}$ except for a fraction of about $2^{-60}$ of the moduli.
For all the other moduli, $\delta_N<2^{-528}$.
We check Lemma~\ref{lem:index} on generated moduli in Appendix~\ref{sec:numerics}.

We therefore draw $g$ once, check $\gcd(g,N)=1$ and set $\tilde g=g^{\beta}$, with no further test.
Computing the order of an arbitrary element is at least as hard as factoring $N$, and we know of no cheaper certificate for a lower bound on $\ord_N(\tilde g)$.
After a failed attempt, we keep $\tilde g$ and take a fresh batch of shots.
If an attempt with a sound base succeeds with probability at least $w$, then $A$ attempts with the same base all fail with probability at most $(1-w)^A+\delta_N$.
A fresh base for each attempt gives $(1-w)^A+A\,\delta_N$ instead, and it discards all the shots and recomputes the tables.

We now state the complete pre-processing, which we call Algorithm~\PREplus{}.

\begin{algobox}{Algorithm \PREplus{} (factoring with the improved pre-processing)}
Input: the modulus $N$ and the key-generation parameter $\alpha$ (Sect.~\ref{sec:rw}). \\
Output: $p$ and $q$.
\begin{enumerate}
  \item \emph{Congruence class} (Sect.~\ref{sec:congruence}).
  Read $\beta$ and $c$ from the residues of $N$ modulo $8$ and modulo $3$, so that $p+q\equiv c\pmod{2\beta}$.
  \item \emph{Window} (Sect.~\ref{sec:window} and~\ref{sec:congruence}).
  Compute $d_{\min}$ and $d_{\max}$ from $N$ and $\alpha$ (Proposition~\ref{prop:congruence}), and get the size $\tilde m$ of the logarithm from their difference (Corollary~\ref{cor:shorter}).
  \item \emph{Base} (Sect.~\ref{sec:one-g}).
  Draw a random $g$ and set $\tilde g=g^{\beta}$.
  \item \emph{Target} (Sect.~\ref{sec:congruence}).
  Compute, as a known power of $g$, the target $\tilde x=\tilde g^{\,\tilde d}\bmod N$ of Proposition~\ref{prop:congruence}, where $\tilde d<2^{\tilde m}$.
  \item \emph{Quantum core and post-processing} (Sect.~\ref{sec:core} and~\ref{sec:post-treatment}).
  Run them on $(\tilde g,\tilde x)$ with $\tilde m$ in place of $m$, to obtain $\tilde d$. The target is centered as in Sect.~\ref{sec:post-treatment}, which replaces $\tilde x$ by $\tilde x\,\tilde g^{-2^{\tilde m-1}}$.
  \item \emph{Factors.}
  Rebuild $p+q$ from $\tilde d$ and solve $z^2-(p+q)z+N=0$.
  On failure, keep $\tilde g$ and take a fresh batch of shots (Sect.~\ref{sec:one-g}).
\end{enumerate}
\end{algobox}

\subsection{Gain over the State of the Art}
\label{sec:pre-sota}

\begin{figure}[!t]
  \centering
  \includegraphics[width=\linewidth]{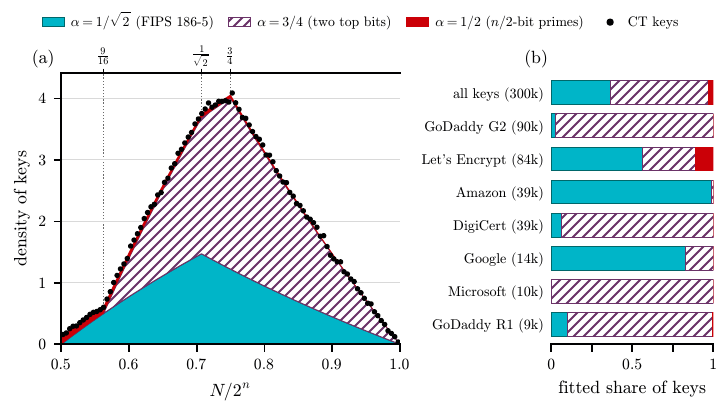}
  \caption{Which key generation produced the RSA-2048 keys of the web, from the leading bits of $300\,009$ distinct moduli sampled from Certificate Transparency logs in December 2026. (a)~Distribution of $N/2^{n}$ (dots), split by a maximum-likelihood fit into the three policies of Sect.~\ref{sec:rw} (stacked layers). At each value of $N/2^n$, the thickness of a layer is the density of keys of that policy. Each policy peaks at $N/2^n=\alpha$. Keys with $\alpha=3/4$ start at $9/16$, and the density of keys with $\alpha=1/\sqrt2$ vanishes at $1/2$, so only keys with $\alpha=1/2$ explain the keys close to $1/2$. (b)~The same split for all keys and for the seven issuing certificate authorities (CAs) with at least $5\,000$ keys.}
  \label{fig:real-keys}
\end{figure}

\begin{figure}[!t]
  \centering
  \includegraphics[width=\linewidth]{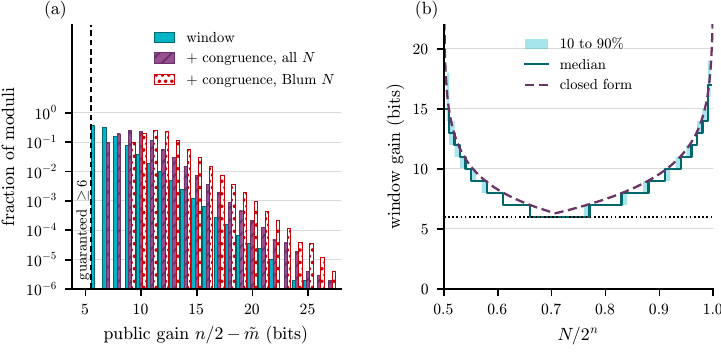}
  \caption{Public gain $n/2-\tilde m$ on $10^6$ RSA-2048 moduli with FIPS~186-5 primes. (a)~Distribution of the gain of the window alone, and with the congruence of Sect.~\ref{sec:congruence} ($\nu\in\{1,2\}$, with the residue modulo $3$), as a fraction of the moduli. No modulus is below the guaranteed $6$ bits. (b)~Gain of the window against $N/2^n$: median and $10$ to $90\,\%$ band of the moduli, and the closed form~\eqref{eq:window-x}. The dotted line is the guaranteed gain.}
  \label{fig:gain}
\end{figure}

\begin{table}[!t]
  \centering
  \caption{Size of the exponent register for RSA-2048 with $s=8$, with the reduction of~\cite{EH17} that~\cite{Gid25,pappalardo2026} use and with Algorithm~\PREplus{}. The values hold for every modulus with FIPS~186-5 primes, and they depend on $N\bmod12$.}
  \label{tab:sota}
  \small
  \setlength{\tabcolsep}{9pt}
  \begin{tabular}{@{}lcccc@{}}
    \toprule
    & \cite{EH17} & \multicolumn{3}{c}{Algorithm~\PREplus}\\
    \cmidrule(l){3-5}
    $N\bmod12$ & & $1$ & $5$ or $7$ & $11$\\
    \midrule
    Bits removed by the window & -- & $6$ & $6$ & $6$\\
    Bits removed by the congruence & -- & $1$ & $2$ & $3$\\
    \midrule
    Bits of the logarithm $\tilde m$ & $1\,024$ & $1\,017$ & $1\,016$ & $1\,015$\\
    Small register $\tilde\tau_s=\lceil\tilde m/s\rceil$ & $128$ & $128$ & $127$ & $127$\\
    Exponent register $n_e=\tilde m+2\tilde\tau_s$ & $1\,280$ & $1\,273$ & $1\,270$ & $1\,269$\\
    Qubits saved & -- & $7$ & $10$ & $11$\\
    \bottomrule
  \end{tabular}
\end{table}

Table~\ref{tab:sota} compares Algorithm~\PREplus{} with the reduction of Ekerå and Håstad~\cite{EH17} used in~\cite{Gid25,pappalardo2026}, which takes the target $x=g^{(N-1)/2}$ and $m=n/2$, so that $n_e=1\,280$ for $s=8$~\cite[Table~5]{pappalardo2026}.
For FIPS~186-5 keys, the exponent register loses $7$, $10$ or $11$ qubits for every modulus, depending on $N\bmod12$.

The gain is larger on average, because the width of the window depends on $N/2^n$ by~\eqref{eq:window-x}.
Figure~\ref{fig:gain}(b) shows the gain of the window as a function of $N/2^n$.
It is smallest at $N/2^n=\alpha$, which is also where the density of the moduli is highest (Fig.~\ref{fig:real-keys}(a)), and it grows on both sides.
To measure the average, we generate $10^6$ RSA-2048 moduli with FIPS~186-5 primes, uniform in the allowed interval.
Figure~\ref{fig:gain}(a) shows the distribution of the gain on these moduli.
The window removes $7.24$ bits on average, and the window with the congruence removes $9.55$ bits.
For $s=8$, the exponent register then has $1\,268.6$ qubits on average, which saves $11.4$ qubits.

The keys of the web mix the three policies of Sect.~\ref{sec:rw} (Fig.~\ref{fig:real-keys}).
The window for $\alpha=1/\sqrt2$ covers $98.6\,\%$ of the $3\times10^5$ moduli that we sampled, and the gain on these keys is $9.43$ bits on average.
This saves $11.2$ qubits on average with respect to the $1\,398$ logical qubits of Table~\ref{tab:cost-ab}.
For the remaining $1.4\,\%$ of the keys, the final check of the factors may fail, and in that case we run the algorithm again with the window for $\alpha=1/2$, which covers every modulus with primes of $n/2$ bits, for two bits less of guaranteed gain (Table~\ref{tab:window}).
Appendix~\ref{sec:numerics} describes these experiments and checks the statements of this section on the generated moduli.

\section{Global Analysis of Shor Cuts}
\label{sec:global}

We can now put together the three main improvements of the previous sections.

\begin{itemize}
	\item \emph{Post-processing} (Sect.~\ref{sec:post-treatment}). The logarithm is recovered from fewer shots. With the target centered as in Sect.~\ref{sec:post-treatment}, for $s = 8$ and a logarithm of $1\,016$ bits, our simulations give $8.026$ shots on average (Table~\ref{tab:reconstruction1016-by-s}). The lattice post-processing of~\cite{Eke20} needs $s+1 = 9$ shots, which~\eqref{eq:shots} turns into $9.1$ shots with the probability $\Pdev$ of our phase oracle, and into $9.2$ shots with the one of~\cite{Gid25}.
	\item \emph{Phase oracle} (Sect.~\ref{sec:phase}). The residues are accumulated in a phase, and there is no accumulator anymore. With the parameters of~\cite{Gid25}, this removes $34$ qubits, and a shot is lost with probability $10^{-4}$ instead of $1.25\,\%$.
	\item \emph{Pre-processing} (Sect.~\ref{sec:pre}). The logarithm is searched in a window of $\tilde m$ bits instead of $m = n/2$ bits. For RSA-2048 moduli with FIPS~186-5 primes, we have $\tilde m \le 1\,016$ when $N\bmod12\neq1$, and $\tilde m \le 1\,017$ otherwise (Table~\ref{tab:sota}). This removes at least $10$ qubits from the exponent register in the first case, and $7$ in the second one.
\end{itemize}

These improvements act on different parts of the algorithm, so they can be used together. The quantum part is the phase oracle of Sect.~\ref{sec:phase} on an exponent register of $n_e = \tilde m+2\tilde\tau_s$ qubits, with $\tilde\tau_s = \lceil\tilde m/s\rceil$, and the post-processing only changes the number of shots. Table~\ref{tab:global} gives the resulting cost with the parameters of~\cite[Table~5]{Gid25}, with $\eta = 20$ and $\tilde m = 1\,016$. The algorithm uses $1\,388$ logical qubits instead of $1\,432$. A shot also needs fewer Toffoli gates, since a shorter exponent register has fewer windows and therefore needs fewer primes. Together with the smaller number of shots, this gives $5.54\times10^{9}$ Toffoli gates in expectation instead of $6.56\times10^{9}$. For the moduli with $N\bmod12=1$, we have $\tilde m = 1\,017$, and the exponent register has three more qubits. The algorithm then uses $1\,391$ logical qubits and $6.95\times10^{8}$ Toffoli gates per shot, and our simulations give $8.016$ shots on average for a logarithm of $1\,017$ bits, which makes $5.57\times10^{9}$ Toffoli gates in expectation.
\begin{table}[!ht]
	\centering
	\caption{Cost for RSA-2048 with the parameters of~\cite{Gid25} ($s = 8$, $w_1 = 6$, $w_3 = 3$, primes of $21$ bits), for the algorithm of~\cite{Gid25}, counted with the same conventions as ours, and for our algorithm with the three improvements ($\tilde m = 1\,016$).}
	\label{tab:global}
	\begin{tabular}{@{}l@{\qquad}r@{\qquad}r@{}}
		\toprule
		& \cite{Gid25} & This work \\
		\midrule
		Bits of the logarithm & $1\,024$ & $1\,016$ \\
		Small register $\tilde\tau_s$ & $128$ & $127$ \\
		Exponent register $n_e$ & $1\,280$ & $1\,270$ \\
		Number of windows $K$ & $214$ & $212$ \\
		Number of primes $|P|$ & $20\,982$ & $20\,785$ \\
		\midrule
		Logical qubits & $1\,432$ & $1\,388$ \\
		Toffoli gates per shot & $7.13\times10^{8}$ & $6.90\times10^{8}$ \\
		Shots & $9.2$ & $8.03$ \\
		Expected Toffoli gates & $6.56\times10^{9}$ & $5.54\times10^{9}$ \\
		\bottomrule
	\end{tabular}
\end{table}

The column of~\cite{Gid25} is the one of Table~\ref{tab:cost-ab}, which is our count of its algorithm (Sect.~\ref{sec:cost-ab}).

Table~\ref{tab:global-rsa} gives the cost of our algorithm for other values of $s$, with $\tilde m = 1\,016$ as above.

\begin{table}[!ht]
	\centering
	\caption{Cost of our algorithm for RSA-2048 with $\tilde m = 1\,016$, for primes of $\ell = 21$ bits, $w_1 = 6$, $w_3 = 3$ and $\sigma = 32$, from the formulas of Appendix~\ref{sec:cost-shot} and Corollary~\ref{cor:cost-rot-t}. The numbers of shots are the averages given by the simulations of the post-processing of Sect.~\ref{sec:post-treatment}, as in Table~\ref{tab:reconstruction1016-by-s}, except the one with a star. The last row is the algorithm of~\cite{Gid25}, as in Table~\ref{tab:global}. The numbers of $T$ gates are rounded up.}
	\label{tab:global-rsa}
	\small
	\setlength{\tabcolsep}{3.5pt}
	\begin{tabular}{@{}lrrrrrrrrrrr@{}}
		\toprule
		& & & & & & & \multicolumn{2}{c}{Per shot} & & \multicolumn{2}{c}{Expected} \\
		\cmidrule(lr){8-9}\cmidrule(l){11-12}
		& Qubits & $s$ & $\tilde\tau_s$ & $n_e$ & $K$ & $|P|$ & Toffoli & $T$ & Shots & Toffoli & $T$ \\
		& & & & & & & \multicolumn{2}{c}{$(10^{8})$} & & \multicolumn{2}{c}{$(10^{9})$} \\
		\midrule
		Our work & $1\,200$ & $31$ & $33$ & $1\,082$ & $181$ & $17\,731$ & $5.40$ & $0.08$ & $44.4^{*}$ & $24.02$ & $0.36$ \\
		& $1\,248$ & $18$ & $57$ & $1\,130$ & $189$ & $18\,519$ & $5.77$ & $0.09$ & $18.48$ & $10.67$ & $0.16$ \\
		& $1\,292$ & $13$ & $79$ & $1\,174$ & $196$ & $19\,208$ & $6.11$ & $0.09$ & $13.13$ & $8.02$ & $0.12$ \\
		& $1\,338$ & $10$ & $102$ & $1\,220$ & $204$ & $19\,996$ & $6.50$ & $0.09$ & $10.06$ & $6.54$ & $0.10$ \\
		& $1\,388$ & $8$ & $127$ & $1\,270$ & $212$ & $20\,785$ & $6.90$ & $0.10$ & $8.03$ & $5.54$ & $0.08$ \\
		& $1\,426$ & $7$ & $146$ & $1\,308$ & $218$ & $21\,376$ & $7.21$ & $0.10$ & $7.02$ & $5.06$ & $0.07$ \\
		& $1\,474$ & $6$ & $170$ & $1\,356$ & $226$ & $22\,165$ & $7.63$ & $0.10$ & $6.01$ & $4.58$ & $0.06$ \\
		\midrule
		\cite{Gid25} & $1\,432$ & $8$ & $128$ & $1\,280$ & $214$ & $20\,982$ & $7.13$ & -- & $9.2$ & $6.56$ & -- \\
		\bottomrule
	\end{tabular}

	\smallskip
	\begin{minipage}{0.96\linewidth}
		\footnotesize
		$^{*}$For $s = 31$, Eq.~\eqref{eq:shots} does not hold, so we follow instead the protocol of~\cite[Table~1]{Eke20}. In our simulations, the lattice post-processing of~\cite{Eke20} succeeds with probability $0.99$ with $44$ shots, and the value $44.4$ is given by~\eqref{eq:shots} with $44$ in place of $s+1$. For this value of $s$, the number of shots that are needed varies much more than for small $s$, and its mean is lower, about $35.4$ when shots are added one at a time until the logarithm is recovered.
	\end{minipage}
\end{table}

Finally, two recent works~\cite{SL26,Li26} obtain estimates that are lower than those of~\cite{Gid25}, with an extensive use of LLMs to optimize the circuits. Optimizing the circuits in this way is not the purpose of our work. However, for the sake of a fair comparison, we also integrated our improvements in the code of~\cite{SL26}, and we give the resulting estimates in Appendix~\ref{sec:cost-other}.

\newpage

\bibliographystyle{splncs04}
\bibliography{cryptobib/add}

\appendix
\newpage
\section{Cost of Each Step}
\label{sec:details}

In this appendix, we go back to the six steps of $Y_i$ and we give, for each of them, a short description together with its cost. By cost, we mean its number of Toffoli gates, its number of $T$ gates when there are some, and its number of auxiliary qubits, which are the qubits used in addition to the registers $E$ and $S$. These two registers hold $n_e + \sigma$ qubits during the whole algorithm, where $\sigma$ is the size of the register $S$. We only present here what is needed to recover the values of Sect.~\ref{sec:cost-ab}, and we gather the resulting cost of a shot in Table~\ref{tab:cost-shot} at the end of this appendix.

\subsection{Parameters and Elementary Operations}
\label{sec:cost-param}

\paragraph{Parameters.}
We first recall the parameters on which the cost of a shot depends. The modulus $N$ has $n$ bits and the logarithm satisfies $0 \le d < 2^m$. The parameter $s$ of \EH{} fixes $\tau_s = \lceil m/s\rceil$, and the exponent register $E$ then has $n_e = m+2\tau_s$ qubits. The exponent is cut into $K = \lceil n_e/w_1\rceil$ windows of $w_1$ bits. For the primes, we take the $|P|$ largest primes of $\ell$ bits, where $|P|$ is the smallest integer for which their product $L$ exceeds $2^{\eta+Kn}$, so that we have $L > 2^{\eta}N^{K}$ as required. Our counts do not take into account the condition that the primes divide none of the multipliers, which depends on $N$, and we show in Appendix~\ref{sec:cost-check} that its effect is negligible. The register $S$ has $\sigma = \ell+\lceil\log_2 n_e\rceil$ qubits, which is the width of~\cite{Gid25} and~\cite{pappalardo2026}. Finally, the exponentiation of step~$3$ and its inverse in step~$5$ work with windows of $w_3$ bits. There are $K_3 = \lceil\ell/w_3\rceil$ such windows, and the exponentiation requires $A_3 = (K_3-2)K_3$ modular additions, as explained in Appendix~\ref{sec:cost-phase}.

\paragraph{Elementary operations.}
We count the operations as in~\cite{pappalardo2026}, which itself follows~\cite{Gid25}. We write $\Lookup(w,n)$ for a table lookup with an address of $w$ qubits and a target of $n$ qubits, $\Add(n)$ for an addition modulo $2^n$ between two registers of $n$ qubits, and $\AddC(n)$ for the addition modulo $2^n$ of a classical constant to a register. We also write $\CX(n)$ for a CNOT gate with $n$ targets and $M_X(n)$ for the measurement of $n$ qubits in the $X$ basis. Recall that these measurements create a phase that depends on the value of some other qubits. We write $\Phaseup(w)$ for the operation that removes such a phase when it depends on $w$ qubits. Finally, $R(\theta)$ is a one-qubit rotation. The costs of these operations are given in Table~\ref{tab:cost-ops}.

\begin{table}[ht]
\centering
\caption{Cost of the elementary operations. The auxiliary qubits are released at the end of the operation, and the target of a lookup is not counted among them.}
\label{tab:cost-ops}
\begin{tabular}{@{}l@{\quad}l@{\quad}l@{\quad}l@{}}
\toprule
Operation & Toffoli gates & Aux.\ qubits & Source \\
\midrule
$\Lookup(w,n)$ & $2^{w}-w-1$ & $w-1$ & \cite[Sect.~3.1]{Gid25} \\
$\Add(n)$, $\AddC(n)$ & $n-1$ & $n-1$ & \cite[Sect.~3.1]{Gid25}, \cite{pappalardo2026} \\
$\Phaseup(w)$ & $2^{\lceil w/2\rceil}+2^{\lfloor w/2\rfloor}-w-2$ & as many & \cite[App.~A.3]{Gid25}, \cite{pappalardo2026} \\
$\CX(n)$, $M_X(n)$ & $0$ & $0$ & \\
$R(\theta)$ & $0$, and $n_T$ $T$ gates & $1$ & \cite{Kli23} \\
\bottomrule
\end{tabular}
\end{table}

\subsection{Rotations}
\label{sec:cost-rot}

Apart from the Clifford gates and the measurements, which we do not count, the only operations of the algorithm that are not made of Toffoli gates are the rotations. For a real number $\theta$, we call rotation of angle $\theta$ the one-qubit gate $R(\theta) : \ket{b} \mapsto e^{i\theta b}\ket{b}$. A shot has $\ell |P|$ rotations in its steps~$4$, and $n_e$ more in its Fourier transform, which can be applied one qubit at a time~\cite{GN96}. Since their angles are arbitrary, these rotations can only be approximated, and there are two standard ways to do so. The first one uses $T$ gates, and it is the one of all the estimates of Sects.~\ref{sec:cost-ab} and~\ref{sec:global}. The second one uses a phase gradient register, and Appendix~\ref{sec:cost-other} relies on it. For each of them, we give a proposition with the precision that is reached and the cost of one rotation, followed by a corollary with the cost of all the rotations of a circuit.

We measure the precision of an operation with the diamond distance. When a unitary $W$ is replaced by a channel $\mathcal E$, for instance a circuit drawn at random or a circuit with a measurement, the diamond distance
\begin{equation*}
	d_\diamond(\mathcal E, W) = \tfrac12\,\|\mathcal E - \mathcal W\|_\diamond , \qquad \text{where } \mathcal W : \rho \mapsto W\rho W^\dagger ,
\end{equation*}
is the largest trace distance between the states obtained by applying $\mathcal E$ and $W$ to the same state, possibly entangled with other qubits. We use this distance because the diamond distances of the operations of a circuit add up, and because their sum bounds the total variation distance between the output distributions of the exact circuit and of the approximate one.

\paragraph{Rotations with $T$ gates.}
We apply each rotation with the mixing with fallback method of~\cite{Kli23}. For each rotation, this method draws at random one of two circuits of Clifford and $T$ gates, which act on the qubit and on one auxiliary qubit that is then measured.

\begin{proposition}[{\cite[Thm.~3.17 and Table~1]{Kli23}}]
\label{prop:cost-rot-t}
Let $0 < \delta < 5\times10^{-5}$. The mixing with fallback method applies a rotation $R(\theta)$ at diamond distance at most $\delta$. It uses one auxiliary qubit and no Toffoli gate. On average over the angle $\theta$, its expected number of $T$ gates is estimated in~\cite[Table~1]{Kli23} as
\begin{equation}
	n_T(\delta) = 0.53\,\log_2\frac{1}{2\delta} + 4.86 .
	\label{eq:cost-nt}
\end{equation}
\end{proposition}

In this statement, the precision is the one that~\cite[Thm.~3.17]{Kli23} guarantees for the two circuits that the method selects, whereas the number of $T$ gates is not given by a theorem. It is the linear fit of the numerical results of~\cite[Table~1]{Kli23}, which are obtained for uniformly random angles, with a fallback step that is needed with probability at most $0.01$. The accuracy is measured there by the diamond norm, which is $2\delta$ for a diamond distance $\delta$, and the fit is given for $2\delta < 10^{-4}$. The largest value over the angles is $0.57\log_2\frac{1}{2\delta}+8.83$ in the same table. Note also that the bound on the precision holds on average over the choice of the circuit, which therefore has to be drawn independently for each rotation, and again for each shot.

\begin{corollary}
\label{cor:cost-rot-t}
Consider a circuit with $A$ rotations, and apply each of them as in Proposition~\ref{prop:cost-rot-t}. In addition to its other gates and qubits, the circuit then costs $A\,n_T(\delta)$ $T$ gates in expectation and one auxiliary qubit, and its output distribution changes by at most $A\,\delta$ in total variation distance. In particular, with
\begin{equation*}
	\delta = \frac{10^{-4}}{\ell |P|+n_e} ,
\end{equation*}
the rotations of a shot of our algorithm cost $(\ell |P|+n_e)\,n_T$ $T$ gates in expectation, where $n_T = n_T(\delta)$ for this value of $\delta$, and the output distribution of the shot is at total variation distance at most $\pi2^{-\eta} + 10^{-4}$ from that of \EH.
\end{corollary}

\begin{proof}
The rotations are applied one after the other, so that they share the auxiliary qubit and their expected numbers of $T$ gates add up. Their diamond distances add up as well, and the sum $A\,\delta$ bounds the total variation distance between the two output distributions. A shot has $A = \ell |P|+n_e$ rotations, for which $A\,\delta = 10^{-4}$, and we conclude with Proposition~\ref{prop:sp-rnspa}. \qed
\end{proof}

\paragraph{Rotations with a phase gradient register.}
The second method uses additions, and therefore Toffoli gates, instead of $T$ gates~\cite{KSV02,Gid18}. A phase gradient register is a register of $n_\varphi$ qubits in the state
\begin{equation*}
	\ket{\varphi} = \frac{1}{\sqrt{2^{n_\varphi}}}\sum_{k=0}^{2^{n_\varphi}-1} \omega_{2^{n_\varphi}}^{-k}\ket{k} .
\end{equation*}
We state the result for several rotations at once. A register holds a value $y$, and we want to apply the phase $e^{i\theta(y)}$, where the angles $\theta(y)$ are known classically. We write $D : \ket{y} \mapsto e^{i\theta(y)}\ket{y}$ for this operation. For one rotation $R(\theta)$ on a qubit, $y$ is the value of this qubit, with $\theta(0) = 0$ and $\theta(1) = \theta$. The following proposition gathers results that are known. Its first item is the basic property of the phase gradient register~\cite{KSV02,Gid18}, its second item is the rounding to the closest integer of~\cite[App.~A.5]{Gid25}, and its third item is the randomized rounding of~\cite[Lemma~2 and Thm.~3]{Low21}. We give a proof in our notation, where the constant of the third item is the one given by~\cite[Lemma~1]{Cam17}.

\begin{proposition}[{\cite{KSV02,Gid18,Gid25,Low21}}]
\label{prop:cost-rot-grad}
Let $t(y)$ be integers. Consider the operation that writes $t(y)$ modulo $2^{n_\varphi}$ in a word of $n_\varphi$ qubits, adds this word to the phase gradient register modulo $2^{n_\varphi}$, and erases the word.
\begin{enumerate}
	\item This operation maps $\ket{y}\ket{\varphi}$ to $\omega_{2^{n_\varphi}}^{t(y)}\ket{y}\ket{\varphi}$. Besides writing and erasing the word, it costs one $\Add(n_\varphi)$, which is $n_\varphi-1$ Toffoli gates and no $T$ gate. It uses the $n_\varphi$ qubits of the word and the $n_\varphi-1$ auxiliary qubits of the addition, in addition to the $n_\varphi$ qubits of the gradient register.
	\item If $t(y)$ is the integer closest to $2^{n_\varphi}\theta(y)/2\pi$ for all $y$, then the operation is at diamond distance at most $\pi2^{-n_\varphi}$ from $D$.
	\item If each $t(y)$ is drawn among the two integers that surround $2^{n_\varphi}\theta(y)/2\pi$, with the probabilities for which its expectation is this value, then the operation is at diamond distance at most $\frac{5}{8}\bigl(2\pi2^{-n_\varphi}\bigr)^2$ from $D$.
\end{enumerate}
\end{proposition}

\begin{proof}
The addition maps $\ket{t}\ket{k}$ to $\ket{t}\ket{k+t \bmod 2^{n_\varphi}}$, and we have $\omega_{2^{n_\varphi}}^{-k} = \omega_{2^{n_\varphi}}^{t}\,\omega_{2^{n_\varphi}}^{-(k+t)}$. The addition therefore maps $\ket{t}\ket{\varphi}$ to $\omega_{2^{n_\varphi}}^{t}\ket{t}\ket{\varphi}$, which gives the first item. For the two other ones, let $\nu(y) = 2\pi t(y)/2^{n_\varphi}-\theta(y)$ be the error on the angle. The operation applies the phase $e^{i(\theta(y)+\nu(y))}$, so its distance to $D$ in operator norm is the maximum of $|e^{i\nu(y)}-1| \le |\nu(y)|$ over $y$, and the diamond distance is at most this norm~\cite[Eq.~(3)]{Cam17}. With the closest integer, we have $|\nu(y)| \le \pi2^{-n_\varphi}$, which gives the second item. With the random choice, let $a = 2\pi2^{-n_\varphi}$. Each choice is within $a$ of $D$ in operator norm, since $|\nu(y)| \le a$. On average over the choices, the operation applies the phase $e^{i\theta(y)}\,\mathbb{E}[e^{i\nu(y)}]$. Since $\nu(y)$ has expectation $0$ and takes two values at distance $a$ from each other, its variance is at most $a^2/4$, and we get $|\mathbb{E}[e^{i\nu(y)}]-1| \le \mathbb{E}[\nu(y)^2]/2 \le a^2/8$. The average of the choices is therefore within $a^2/8$ of $D$. By~\cite[Lemma~1]{Cam17}, a random choice among unitaries that are within $a$ of $D$, and whose average is within $b$ of $D$, is at diamond distance at most $\frac{a^2}{2}+b$ from $D$. With $b = a^2/8$, this gives the third item. \qed
\end{proof}

For one rotation on a qubit, the word is written with CNOT gates controlled by this qubit. For several rotations at once, the word is given by a table lookup addressed by $y$, and it is erased by a measurement as in step~$1$. As for the mixing of the first method, the third item holds on average over the choices, and they have to be drawn independently for each addition, and again for each shot. The bound of this item is the square of the one of the second item, up to a constant, so that a register of half the size reaches the same precision.

\begin{corollary}
\label{cor:cost-rot-grad}
Consider a circuit with $A$ operations as in Proposition~\ref{prop:cost-rot-grad}, with the random choice of its third item. Besides writing and erasing the words, these operations cost $A\,(n_\varphi-1)$ Toffoli gates and no $T$ gate. They use the $n_\varphi$ qubits of the gradient register during the whole circuit, and $2n_\varphi-1$ more qubits during each operation. The output distribution of the circuit changes by at most $\frac{5}{8}A\,\bigl(2\pi2^{-n_\varphi}\bigr)^2$ in total variation distance. In particular, for $n_\varphi = 18$ and $A \le 168\,000$, this distance is less than $10^{-4}$.
\end{corollary}

\begin{proof}
The Toffoli gates and the diamond distances of the $A$ operations add up as in the proof of Corollary~\ref{cor:cost-rot-t}. For $n_\varphi = 18$, each operation is at diamond distance less than $3.6\times10^{-10}$ from the exact one, and $168\,000$ of them remain below $10^{-4}$. \qed
\end{proof}

The state $\ket{\varphi}$ is not consumed by the additions, so that it is prepared once, with rotations of the first kind~\cite[App.~A.5]{Gid25}. We do not use this second method in our own algorithm, but it is the one that fits the circuits of~\cite{SL26}, as we explain in Appendix~\ref{sec:cost-other}.

\subsection{Step 1: $\SumUpdate_i$}
\label{sec:cost-sum}

Recall that this step moves the register $S$ from the sum $S_{i-1}(e)$ of the previous prime to the sum $S_i(e)$ of the current one. This is done one window of $e$ at a time. For each of the $K$ windows, we perform one $\Lookup(w_1,\sigma)$ addressed by this window, which writes a word of $\sigma$ bits in an auxiliary register. This word is the difference $\log_{g_i}(\Mwin{t})-\log_{g_{i-1}}(\Mwin{t})$ between the logarithm of the multiplier of this window for $p_i$ and its logarithm for $p_{i-1}$. It is stored modulo $2^{\sigma}$. We then add this word to the register $S$ with an $\Add(\sigma)$, and we free the auxiliary register by measuring it in the $X$ basis. This is exactly the subroutine \textsc{ComputeExponent} of~\cite{pappalardo2026}, which follows~\cite{Gid25}. Over the $|P|$ primes, step~$1$ costs in total
\begin{equation*}
	|P|\,K\,\bigl(2^{w_1}-w_1-1\bigr) + |P|\,K\,(\sigma-1)
\end{equation*}
Toffoli gates. Regarding space, and assuming $w_1 \le \sigma$, it uses at most $2\sigma-1$ auxiliary qubits, which are the table word and the $\sigma-1$ qubits required by an addition.

\subsection{Steps 2 and 6: $\Reduce_i$ and Its Inverse}
\label{sec:cost-red}

In step~$2$, we replace the sum $S_i(e)$ by its quotient and its remainder modulo $p_i-1$. This is a long division in binary with one division step per bit of the quotient, which gives $\sigma-\ell = \lceil\log_2 n_e\rceil$ division steps. In a division step, we subtract $p_i-1$ from $\ell+1$ qubits of the register with an $\AddC(\ell+1)$ and, when the result is negative, we add it back with an $\Add(\ell)$ from an auxiliary register of $\ell$ qubits. This is the subroutine \textsc{ReduceExponent} of~\cite{pappalardo2026}. Step~$6$ applies the inverse operations and has the same cost. Over the $|P|$ primes, each of these two steps therefore costs
\begin{equation*}
	|P|\,(\sigma-\ell)\,(2\ell-1)
\end{equation*}
Toffoli gates and uses at most $2\ell$ auxiliary qubits.

\subsection{Steps 3, 4 and 5: $\Exp_i$, $\Phase_i$ and $\Exp_i^{-1}$}
\label{sec:cost-phase}

These three steps are where the phase is actually applied. We want to apply the phase $\omega_{p_i}^{\mu_{z,i}r_i(e)}$ with $r_i(e) = g_i^{\Sred_i(e)} \bmod p_i$. We follow the standard approach, which computes the residue $r_i(e)$ in an auxiliary register, applies the phase on this register and then erases the residue.
\begin{itemize}
	\item In step~$3$, $\Exp_i$ computes the residue in an auxiliary register of $\ell$ qubits with a windowed exponentiation. It starts with a $\Lookup(2w_3,\ell)$, which directly gives the product of the first two windows. Each of the $K_3-2$ other windows then takes one modular multiplication, which is made of $K_3$ modular additions, one for each window of $w_3$ bits of the current product. This gives $A_3 = (K_3-2)K_3$ modular additions. Each of them consists of a $\Lookup(2w_3,\ell+1)$, addressed by a window of the exponent and a window of the product, an $\Add(\ell+1)$ and an $\Add(\ell)$.
	\item In step~$4$, $\Phase_i$ applies the phase, with one rotation on each of the $\ell$ qubits of the residue.
	\item In step~$5$, $\Exp_i^{-1}$ erases the residue. It requires $2A_3$ modular additions, each of them followed by a $\Phaseup(2w_3)$, and a last $\Phaseup(2w_3)$ at the end. On average, $A_3$ of these additions also need a correction, which consists of a $\Lookup(2w_3,\ell)$ and an $\Add(\ell+1)$.
\end{itemize}
The operations $\Exp_i$ and $\Exp_i^{-1}$ are the subroutines \textsc{ComputeResidue} and \textsc{ComputeResidue}$^\dagger$ of~\cite{pappalardo2026}, which follow~\cite{Gid25}. In these works, the residue is added to an accumulator between the two operations, whereas here it only receives a phase. Let $t_3 = 2^{w_3+1}-2w_3-2$ be the cost of a $\Phaseup(2w_3)$. Counting the lookups, the additions and the $\Phaseup$ operations in this order, steps~$3$ and~$5$ together cost for each prime
\begin{equation}
	c_3 = (4A_3+1)\bigl(2^{2w_3}-2w_3-1\bigr) + A_3\,(7\ell-3) + (2A_3+1)\,t_3
	\label{eq:cost-c3}
\end{equation}
Toffoli gates, and step~$4$ costs the $\ell\,n_T$ $T$ gates of its rotations. As long as $2w_3-1 \le \ell$ and $t_3 \le 2\ell+2$, steps~$3$ and~$5$ use at most $4\ell+2$ auxiliary qubits. They consist of three registers of $\ell$, $\ell+1$ and $\ell+1$ qubits, and of the $\ell$ qubits required by an addition. Step~$4$ only uses the register of the residue and the auxiliary qubit of a rotation.

\subsection{Cost of a Shot}
\label{sec:cost-shot}

We can now put everything together. In addition to the six steps, a shot contains the operator $\Unc$, the removal of the phases created by the measurements of step~$1$ and of $\Unc$, and the Fourier transform. The operator $\Unc$ costs one more pass of step~$1$. The phase that we have to remove is a product of phases that each depend on a single window of $e$, so we remove it with $K$ operations $\Phaseup(w_1)$, one per window, each of cost $t_1 = 2^{\lceil w_1/2\rceil}+2^{\lfloor w_1/2\rfloor}-w_1-2$~\cite[App.~A.3]{Gid25}. The costs of all the parts of a shot are gathered in Table~\ref{tab:cost-shot}.

\begin{table}[ht]
	\centering
	\caption{Cost of a shot. The last column is the total number of qubits in use, including the register $E$ and, in the first five rows, the register $S$, which is back to $\ket{0}$ after $\Unc$. It holds for $w_1 \le \sigma$ and under the two conditions on $w_3$ of Appendix~\ref{sec:cost-phase}.}
	\label{tab:cost-shot}
	\small
	\begin{tabular}{@{}l@{\hspace{0.8em}}l@{\hspace{0.8em}}l@{\hspace{0.8em}}l@{}}
		\toprule
		Part & Toffoli gates & $T$ gates & Qubits \\
		\midrule
		Step $1$ & $|P|K\,(2^{w_1}-w_1-1) + |P|K(\sigma-1)$ & $0$ & $n_e+3\sigma-1$ \\
		Steps $2$ and $6$ & $2|P|(\sigma-\ell)(2\ell-1)$ & $0$ & $n_e+\sigma+2\ell$ \\
		Steps $3$ and $5$ & $|P|\,c_3$ & $0$ & $n_e+\sigma+4\ell+2$ \\
		Step $4$ & $0$ & $\ell |P|\,n_T$ & $n_e+\sigma+\ell+1$ \\
		$\Unc$ & $K\,(2^{w_1}-w_1-1) + K(\sigma-1)$ & $0$ & $n_e+3\sigma-1$ \\
		$\Phaseup$ & $K\,t_1$ & $0$ & $n_e+t_1$ \\
		Fourier transform & $0$ & $n_e\,n_T$ & $n_e+1$ \\
		\bottomrule
	\end{tabular}
\end{table}

Summing the Toffoli gates of this table, we obtain that a shot costs
\begin{equation}
	(|P|+1)\,K\,\bigl(2^{w_1}-w_1+\sigma-2\bigr) + K\,t_1 + 2|P|\,(\sigma-\ell)(2\ell-1) + |P|\,c_3
	\label{eq:cost-tof}
\end{equation}
Toffoli gates, as well as $(\ell |P|+n_e)\,n_T$ $T$ gates, with $c_3$ and $n_T$ as above. For the number of qubits, we take the maximum over the last column. Assuming $t_1 \le \sigma+4\ell+2$, a shot uses
\begin{equation}
	n_e + \max\bigl\{3\sigma-1,\ \sigma+4\ell+2\bigr\}
	\label{eq:cost-qubits}
\end{equation}
qubits, where the first term of the maximum is reached in step~$1$ and the second one in steps~$3$ and~$5$. With the parameters of Sect.~\ref{sec:cost-abparam}, these formulas give the values of Table~\ref{tab:cost-ab}, and we detail this computation in Appendix~\ref{sec:cost-check}.

\subsection{Detailed Values for $s = 8$}
\label{sec:cost-check}

We end this appendix with the detail of the values of Table~\ref{tab:cost-ab}, so that they can be checked by hand. Recall that we take $n = 2\,048$, $m = 1\,024$, $s = 8$, $w_1 = 6$, $w_3 = 3$, $\ell = 21$ and $\eta = 20$. We then have $\tau_s = 128$, $n_e = 1\,280$, $K = 214$ and $\sigma = 32$, and the product of the primes has to exceed $2^{\eta+Kn}$ with $\eta+Kn = 438\,292$. The $20\,982$ largest primes of $21$ bits go from $2\,097\,143$ down to $1\,793\,761$. The sum of their logarithms in base $2$ is $438\,309.5$, and it is only $438\,288.7$ without the smallest of them, which gives $|P| = 20\,982$.

For a given modulus $N$, the primes that divide one of the multipliers $\Mwin{t}$ have to be skipped, and they are replaced by the next primes of $21$ bits. The nonzero values of the windows give $213\times63+3 = 13\,422$ multipliers. If we model them as uniform modulo each prime $p$, then $p$ divides one of them with probability about $13\,422/p$, which is between $0.6\,\%$ and $0.8\,\%$ for the primes above. In expectation, about $145$ of these primes are skipped, and $|P|$ increases by at most one, so the values of Table~\ref{tab:cost-ab} do not change at the precision of this table.

Let us now count the Toffoli gates. In step~$1$ and in $\Unc$, each window costs $2^{w_1}-w_1+\sigma-2 = 88$ Toffoli gates, and we have $t_1 = 8$ for $\Phaseup$. In steps~$2$ and~$6$, each prime costs $2\,(\sigma-\ell)(2\ell-1) = 902$ Toffoli gates. In steps~$3$ and~$5$, we have $K_3 = 7$, $A_3 = 35$ and $t_3 = 8$, so that Eq.~\eqref{eq:cost-c3} gives
\begin{equation*}
	c_3 = 141\times57 + 35\times144 + 71\times8 = 13\,645 .
\end{equation*}
The resulting numbers of Toffoli gates are given in the last column of Table~\ref{tab:cost-check}. As for the rotations, a shot has $\ell |P|+n_e = 441\,902$ of them. Corollary~\ref{cor:cost-rot-t} then gives $\delta = 2.26\times10^{-10}$ and $n_T = 21.31$, for a total of $9.42\times10^{6}$ $T$ gates. Finally, the maximum of Eq.~\eqref{eq:cost-qubits} is reached by its second term, and a shot uses $n_e+\sigma+4\ell+2 = 1\,398$ qubits.

\begin{table}[ht]
	\centering
	\caption{Toffoli gates of a shot for RSA-2048 with the parameters of Sect.~\ref{sec:cost-abparam}, for the algorithm of~\cite{Gid25} and for ours, both with our $20\,982$ primes of $21$ bits.}
	\label{tab:cost-check}
	\begin{tabular}{@{}l@{\qquad}l@{\qquad}r@{\qquad}r@{}}
		\toprule
		Part & Toffoli gates & \cite{Gid25} & This work \\
		\midrule
		Step $1$ and $\Unc$ & $88\,(|P|+1)\,K$ & $395\,151\,856$ & $395\,151\,856$ \\
		$\Phaseup$ & $8\,K$ & $1\,712$ & $1\,712$ \\
		Steps $2$ and $6$ & $902\,|P|$ & $18\,925\,764$ & $18\,925\,764$ \\
		Steps $3$ and $5$ & $13\,645\,|P|$ & $286\,299\,390$ & $286\,299\,390$ \\
		Accumulation & $622.5\,|P|$ & $13\,061\,295$ & -- \\
		\midrule
		Total & & $713\,440\,017$ & $700\,378\,722$ \\
		\bottomrule
	\end{tabular}
\end{table}

The other column of this table is the same computation for the algorithm of~\cite{Gid25}, in which the accumulation of the residues costs $622.5$ Toffoli gates for each prime, according to the operation counts of~\cite{pappalardo2026}. The reason why we trust these formulas is that they count the subroutines that we share with~\cite{pappalardo2026} as it does. Indeed, with the parameters of~\cite{pappalardo2026}, namely primes of $20$ bits, $\sigma = 31$, its $22\,658$ primes and an accumulation of $498$ Toffoli gates for each prime, they give $756\,208\,422$ Toffoli gates for a shot, and~\cite{pappalardo2026} reports $7.56\times10^{8}$.

\clearpage
\section{Combination with LLM-Based Circuit Optimizations}
\label{sec:cost-other}

In this appendix, we combine our improvements with the circuits of~\cite{SL26}, as announced at the end of Sect.~\ref{sec:global}. Compared with~\cite{Gid25} and~\cite{pappalardo2026}, the circuits of~\cite{SL26,Li26} share the table lookups of step~$1$ between $B$ primes, they use narrower sum registers, and they merge the last multiplication with the accumulation~\cite[Sect.~3]{SL26}, \cite[Sect.~II]{Li26}. We did not verify the counts of these two works, and we do not use any of these techniques in the estimates of Sects.~\ref{sec:cost-ab} and~\ref{sec:global}. We only consider the circuits of~\cite{SL26} here, because, according to the published figures, for each circuit of~\cite{Li26} there is one in~\cite{SL26} with at most as many qubits and fewer expected Toffoli gates.

These circuits still add their output to an accumulator of $\kappa = 33$ qubits, with at most seven additions for each prime~\cite[Sect.~3.3 and App.~A.5]{SL26}, and this is where the phase oracle applies. We keep the circuits as they are, we replace the accumulator by a phase gradient register of $n_\varphi = 18$ qubits, and each addition now adds the phase of its word, rounded at random as in the third item of Proposition~\ref{prop:cost-rot-grad}. More precisely, each word that the circuits add to the accumulator for a prime $p_i$ stands for a residue $t$ modulo $p_i$, and we replace it in the table by the word of the phase $\mu_{z,i}t/p_i$ of Sect.~\ref{sec:sp-decomp}. By~\eqref{eq:decomp-target}, the phases of all the words of a shot then add up to $c_z\Vbar(e)/L$ modulo $1$ before rounding, and our scripts check this identity. With fewer than $24\,000$ primes, a shot has at most $168\,000$ such additions, and by Corollary~\ref{cor:cost-rot-grad} all the roundings of a shot change its output distribution by less than $10^{-4}$. As for our pre-processing, it only changes the size of the exponent register, which becomes $n_e = \tilde m+2\lceil\tilde m/s\rceil$ with $\tilde m = 1\,016$, as in Sect.~\ref{sec:global}. Our post-processing only changes the number of shots. As in Sect.~\ref{sec:global}, we count the average numbers of shots given by the simulations of the post-processing of Sect.~\ref{sec:post-treatment}, namely the $8.026$ shots of Table~\ref{tab:reconstruction1016-by-s} for the circuit with $s = 8$ and its $10.057$ shots for the two circuits with $s = 10$. For the three circuits with $s = 14$, which this table does not have, we count the $14.191$ shots given by the same simulations.

We made these changes in the code of six circuits of~\cite[Table~5]{SL26}, and we ran them in the benchmark of~\cite{SL26}, in which we only replaced the test of the output by a test of the phase. The modified circuits and the scripts are available at~\cite{GoudarziChailloux_ShorCutsScripts}. Table~\ref{tab:cost-win} gives the numbers of qubits and of Toffoli gates that this benchmark measures.

\begin{table}[!ht]
	\centering
	\caption{Circuits of~\cite[Table~5]{SL26} for RSA-2048 between $1\,200$ and $1\,500$ qubits, namely its smallest one and its best one within each bound $1\,300, 1\,350, \dots, 1\,500$ on the qubits, as published and with the phase oracle and our pre-processing ($\tilde m = 1\,016$). Here $B$ is the number of primes that share a lookup. The first two rows are two different circuits with the same parameters, and only in the first one does an addition into the accumulator take several lookups. The expected numbers of Toffoli gates are in units of $10^{9}$ and, as in~\cite{SL26}, they are the cost of a shot times the number of shots, divided by the fraction of the shots that are kept, without the factor $0.99$ of~\eqref{eq:shots}. The number of shots is $s+1$ for the circuits of~\cite{SL26}. For ours, it is the average number of shots of our post-processing, namely $8.026$ when $s = 8$, $10.057$ when $s = 10$ and $14.191$ when $s = 14$.}
	\label{tab:cost-win}
	\small
	\setlength{\tabcolsep}{8pt}
	\begin{tabular}{@{}ccc@{\qquad}rr@{\qquad}rr@{}}
		\toprule
		& & & \multicolumn{2}{c}{\cite{SL26}} & \multicolumn{2}{c}{With our improvements} \\
		\cmidrule(r){4-5}\cmidrule{6-7}
		$s$ & $w_1$ & $B$ & Qubits & Toffoli & Qubits & Toffoli \\
		\midrule
		$14$ & $7$ & $1$ & $1\,271$ & $11.02$ & $1\,245$ & $7.55$ \\
		$14$ & $7$ & $1$ & $1\,298$ & $5.99$ & $1\,273$ & $5.33$ \\
		$14$ & $7$ & $2$ & $1\,342$ & $4.27$ & $1\,317$ & $3.75$ \\
		$10$ & $7$ & $2$ & $1\,400$ & $3.40$ & $1\,375$ & $2.92$ \\
		$8$ & $7$ & $2$ & $1\,450$ & $2.99$ & $1\,425$ & $2.50$ \\
		$10$ & $7$ & $5$ & $1\,500$ & $2.54$ & $1\,475$ & $2.16$ \\
		\bottomrule
	\end{tabular}
\end{table}

With the phase oracle and our pre-processing, the circuits use $25$ or $26$ fewer qubits than those of~\cite{SL26}, of which $15$ or $16$ come from the accumulator and $10$ from the exponent register. With $s+1$ shots, they would also need $6$ to $7\,\%$ fewer Toffoli gates in expectation, because the exponent register and the additions are shorter, and because the approximations made on the accumulator in~\cite{SL26} no longer cost any shot. This gain would be $28\,\%$ for the smallest circuit, in which an addition into the accumulator takes several lookups, whereas one is enough for the phase gradient register. With the numbers of shots of our post-processing, which are those of Table~\ref{tab:cost-win}, the gain is between $11$ and $16\,\%$, and $31\,\%$ for the smallest circuit.

Note that the fraction of the shots that are kept is not measured by the benchmark. For the circuits of~\cite{SL26}, it is the one that~\cite{SL26} reports. For ours, it is one minus the bounds on the total variation distance to \EH{}, namely the overflow term of the sum registers given in~\cite{SL26}, the roundings above and the term $\pi2^{-\eta}$ of Proposition~\ref{prop:sp-rnspa}. The preparation of the phase gradient register is not counted.

\section{Numerical Validation of the Pre-Processing}
\label{sec:numerics}

In this appendix, we describe the experiments of Sect.~\ref{sec:pre}. We check its statements on generated moduli, we determine which key generation produced the keys of the web, and we measure the index of a random base.

\paragraph{Generated moduli.}
We generate $10^6$ RSA-2048 moduli with FIPS~186-5 primes, that is $\alpha=1/\sqrt2$.
The primes are uniform in the allowed interval, with $\gcd(p-1,65537)=1$ as in real key generation.
On every modulus we check Lemma~\ref{lem:sum-window} and the bounds on $\tilde d$ of Proposition~\ref{prop:congruence}, both for $(\beta,c)=(1,2)$ and for the class of $N$.
None of them is ever violated.
On $2\,000$ random moduli we also check the identity of Proposition~\ref{prop:congruence} for $\tilde g=g^{\beta}$, and it holds on all of them.
In every class of $N\bmod64$, $N$ fixes exactly the $\nu+1$ low bits of $p+q$ given by~\eqref{eq:congruence} and no more.
In every class of $N\bmod9$, $N$ fixes $p+q\bmod3$ exactly when $N\equiv2\pmod3$, and never fixes $p+q\bmod9$.
No modulus saves less than its guaranteed value of Table~\ref{tab:window}.
The expected gain is $7.24$ bits for the window alone and $9.55$ bits with the congruence, of which the residue modulo $3$ contributes $0.81$.
For $s=8$, the exponent register then has $1\,268.6$ qubits on average, that is $11.4$ qubits saved.
As a function of $N/2^n$, the median saving follows~\eqref{eq:window-x}.

Figure~\ref{fig:gain} in Sect.~\ref{sec:pre-sota} shows these distributions.

\begin{remark}[Beyond the guaranteed window]
\label{rem:beyond}
The window covers every $p,q$ allowed by the size interval.
The actual $\tilde d$ is usually much smaller, because $p$ and $q$ are rarely at the extremes of their interval.
A smaller $\tilde m$ would cover only part of the moduli.
For a given $N$ this failure is deterministic, and re-running does not help.
In the model of Sect.~\ref{sec:rw}, $\tilde d\approx(p-q)^2/(8\beta\sqrt N)$, and the probability that $\lvert p-q\rvert$ falls below a small threshold grows linearly with the threshold.
Each bit saved beyond the window therefore divides the covered fraction by about $\sqrt2$.
The first bit costs less, because $\tilde m$ rounds the width of the window up to a power of two.
\end{remark}

We observe this on the generated moduli.
Saving one bit beyond the window of each modulus still covers $85\,\%$ of the moduli.
Each further bit divides the covered fraction by a factor between $1.40$ and $1.43$, up to $19$ bits beyond the window, against $\sqrt2\approx1.414$.
Measured from the guaranteed window instead, a saving of $10$ bits instead of $6$ still covers about half of the moduli.

\paragraph{Real keys.}
For a deployed key only $N$ is known, so the window cannot be checked directly.
We test instead which key-generation policy produced the key.
We sample $300\,009$ distinct RSA-2048 moduli from the eleven Certificate Transparency logs~\cite{RFC6962} open in December 2026, by random blocks of entries.
Each policy of Sect.~\ref{sec:rw} gives a known density for $N/2^n$.
A maximum-likelihood fit of the three densities gives the share of each policy (Fig.~\ref{fig:real-keys}).
It finds $36.4\pm0.6\,\%$ of keys with $\alpha=1/\sqrt2$, $60.5\pm0.5\,\%$ with $\alpha=3/4$ and $3.1\pm0.1\,\%$ with $\alpha=1/2$.
A $\chi^2$ test does not reject the fit, with a p-value of $0.20$.
The share of $\alpha=1/2$ is below $3.3\,\%$ at the $95\,\%$ level.
The shares depend strongly on the issuing CA.
Keys certified by Amazon are almost all FIPS keys.
Those certified by GoDaddy, DigiCert and Microsoft mostly have their two top bits set.
The keys with $\alpha=1/2$ come almost only from Let's Encrypt, where they make up $11\,\%$.

A key with $\alpha=1/2$ falls outside the window for $\alpha=1/\sqrt2$ exactly when its smaller prime is below $\sqrt2\,2^{n/2-1}$.
Given that $N$ has $n$ bits, this happens with probability
\begin{equation*}
  1-\frac{(2-\sqrt2)^2}{2-2\ln2}\approx0.44.
\end{equation*}
The window for $\alpha=1/\sqrt2$ therefore covers $98.6\,\%$ of the sampled keys, and at least $98.5\,\%$ at the $95\,\%$ level.
On the covered keys, the window and the congruence gain $9.43$ bits on average, that is $11.2$ qubits, close to the generated FIPS keys (Sect.~\ref{sec:pre-sota}).
For the other keys the final check may fail for every base, so repeated failures point to the key generation and not to $\tilde g$.
For a key of unknown origin, the window for $\alpha=1/2$ covers every key, for two bits less of guaranteed gain (Table~\ref{tab:window}).

\begin{figure}[t]
  \centering
  \includegraphics[width=\linewidth]{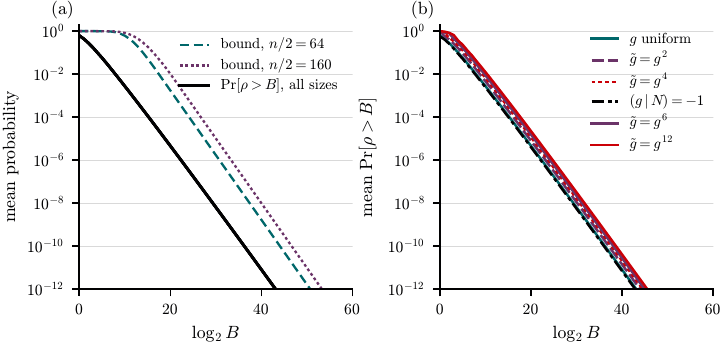}
  \caption{Exact tail of the index $\rho=\lambda(N)/\ord_N(g)$, averaged over $2\times10^4$ moduli with FIPS~186-5 primes of each size. (a)~Uniform base against the bound $\ndiv(\lambda(N))/B$ of Lemma~\ref{lem:index}, for primes of $64$ and $160$ bits. The bounds for $96$ and $128$ bits lie in between. The tail itself is the same for the four sizes. (b)~The bases $\tilde g=g^{\beta}$ of Algorithm~\PREplus{} with $\beta\in\{2,4,6,12\}$, a uniform base, and a uniform base with Jacobi symbol $-1$, for $160$-bit primes.}
  \label{fig:rho}
\end{figure}

\paragraph{Index of a random base.}
On moduli with primes of $64$ to $160$ bits, $p-1$ and $q-1$ can be factored.
The primary parts of the orders are then independent, so the exact law of $\rho$ follows from the factorizations, with no sampling noise.
We take $2\times10^4$ moduli for each of the three policies of Sect.~\ref{sec:rw} and each prime size of $64$, $96$, $128$ and $160$ bits.
Lemma~\ref{lem:index} holds on all $2.4\times10^5$ moduli, and for every power of two $B$ the exact tail $\Pr[\rho>B]$ never exceeds $0.18$ times the bound $\ndiv(\lambda(N))/B$.
A uniform base has $\rho=1$ with probability about $0.376$ and $\rho\le2$ with probability about $0.561$, for every policy and prime size.
The $99.9\,\%$ quantile of $\ndiv(\lambda(N))$ grows from $2^{15.9}$ for $64$-bit primes to $2^{19.5}$ for $160$-bit primes, and the largest value is $2^{22.6}$.
Figure~\ref{fig:rho} shows the tails for FIPS primes.
Finally, on the $10^6$ generated RSA-2048 moduli, $h_N=2$ occurs with frequency $0.4955$, against the prediction $\tfrac34\prod_{\ell\ge3}\bigl(1-(\ell-1)^{-2}\bigr)\approx0.4951$, where $\ell$ runs over the odd primes.

\end{document}